\documentclass[11pt]{article}

\usepackage{amsmath,amsthm,latexsym,amssymb,amsfonts,epsfig,slashed}

\newcommand{\be}{\begin{equation}}
\newcommand{\ee}{\end{equation}}
\newcommand{\ba}{\begin{eqnarray}}
\newcommand{\ea}{\end{eqnarray}}

\title{{\sf Canonical analysis of quadratic, Lorentz invariant, massless, symmetric tensor actions}}
\author{{\sf T. Thiemann}$^{1,2}$\thanks{{\sf thomas.thiemann@fau.de}}\\
\\
{\sf $^1$ Inst. for Quantum Gravity, FAU Erlangen -- N\"urnberg,}\\
{\sf Staudtstr. 7, 91058 Erlangen, Germany}\\
{\sf $^2$ Erlangen Centre for Astroparticle Physics, FAU Erlangen -- N\"urnberg,}\\
{\sf Nikolaus-Fiebiger-Str. 2, 91058 Erlangen, Germany}
}
\date{{\small\sf \today}}

\makeatletter
\@addtoreset{equation}{section}
\makeatother

\begin{document}

\maketitle

{\sf

\begin{abstract}
To explore the possibility that the graviton carries mass, massive gravity actions are considered.
These are Lorentz invariant actions quadratic in a spin two field and its first derivatives
which thus capture five 
propagating degrees of freedom in four spacetime dimensions.

In the present work we consider general Lorentz invariant actions quadratic in the first derivatives of 
a symmetric tensor field, i.e. there is no potential or mass term. Depending on the values of 
the parameters, these actions describe ten, three or two propagating degrees of freedom. The theory 
with three propagating degrees of freedom is of interest as the second order contribution to the 
reduced graviton phase space sector of full non-linear general relativity coupled to the standard model.
\end{abstract}

\section{Introduction}
\label{s1}

The second order truncation of the non-linear Einstein-Hilbert action for general relativity 
is a Lorentz invariant action which depends on the first spacetime derivatives of the graviton field.
The latter is defined as the difference between the curved and flat metric tensor. It describes a 
helicity two field with two propagating degrees of freedom in four spacetime dimensions. 
When adding a mass term (i.e. free of derivatives) for the 
graviton one obtains an action which describes a spin two field with five propagating degrees 
of freedom known as the Fierz-Pauli action \cite{1}. 
For a review of massive gravity actions see \cite{2}. A background independent and ghost free covariant extension
of these massive actions is unknown to date. 

In the present article we study a related but
different question: If one constructs the reduced (with respect to the gauge constraints)
Hamiltonian of 
full non-linear general relativity and coupled to the standard model in four spacetime dimensions 
and uses not all gravity modes to reduce all spacetime diffeomorphism constraints one finds a reduced phase space 
coordinatised by by more than two gravitational modes. If one expands that non-linear Hamiltonian to second order 
in the graviton field one finds a Hamiltonian quadratic in the first order spatial derivatives 
of those graviton modes and quadratic in their conjugate momenta. Therefore
the natural question arises whether that truncated Hamiltonian results from the reduction of a
Lorentz invariant action quadratic in the first spacetime derivatives of the graviton field i.e. 
without a mass term. Such an underlying action therefore would select a Lorentz invariant 
Fock representation of those more than two gravitational modes. To address this question we consider the most general 
Lorentz invariant action quadratic in the first spacetime derivatives of the graviton field and perform 
the symplectic reduction. These actions are described by four real parameters and for a certain range 
of those parameters we indeed find a match between the quadratic theory and the quadratic truncation of the 
non-linear theory.\\
\\
This work is organised as follows:\\

In section \ref{s2} we define the theory space in terms of four real parameters for the Lagrangian.

In section \ref{s3} we perform the Legendre transform and must distinguish between three cases, 
depending on the choice of parameters: Either the Legendre transform is non-singular, or there 
are respectively three or four primary constraints. 

In section \ref{s4} we carry out the Dirac algorithm \cite{4} for those constraints. 
These trigger respectively zero, three or four secondary constraints upon stabilising the
primary constraints dynamically. Stabilising the secondary constraints triggers respectively 
zero, one and zero tertiary constraints. The tertiary constraints turn out to be stable already and all 
constraints are first class. Thus the reduced phase space depends on respectively ten, three and two 
propagating degrees of freedom.

In section \ref{s5} we derive the reduced phase space via symplectic reduction i.e. isolating 
the pure gauge and gauge invariant canonical pairs that coordinatise the full phase space.

In section \ref{s6} we construct the reduced Hamiltonian that determines the dynamics of the 
observables and introduce respective gauge fixing conditions for the gauge sector. 

In section \ref{s7} we construct dynamically stable gauge fixing conditions which in particular determine lapse 
and shift.

In section \ref{s8} we summarise and discuss the relation between the present theories with three propagating degrees 
and quadratic truncations of reduced phase space formulations of general relativity with 
matter coupling. 

In the appendices we show that the Lorentz invariant origin of the present theories 
results in Lorentz invariant two point function for the linearised Riemann tensor 
in the corresponding Fock representation despite the fact that heavily Lorentz covariance
breaking gauge conditions are used. 
.

\section{Theory space}
\label{s2}

Let $g_{\mu\nu},\,\mu,\nu,\rho,..=0,1,2,3$ be the curved spacetime metric of Lorentzian signature, 
$\eta_{\mu\nu}$ the flat Minkowski metric and 
\be \label{2.1}
h_{\mu\nu}:=g_{\mu\nu}-\eta_{\mu\nu} 
\ee 
the graviton field. The non-linear Einstein-Hilbert Lagrangian with zero cosmological constant is given by
\be \label{2.2}       
G_{{\sf N}} L_{{\sf EH}}=\sqrt{|\det(g)|}\; R(g)
\ee
where 
\be \label{2.3}
R(g)=g^{\mu\rho}\; R_{\mu\nu\rho}\;^\nu,\;R_{\mu\nu\rho}\;^\sigma=-2\partial_{[\mu} \Gamma^\sigma_{\nu]\rho}
+2 \Gamma^\lambda_{\rho[\mu} \Gamma^\sigma_{\nu]\lambda},\; 
2g_{\mu\sigma}\Gamma^\sigma_{\nu\rho}=2g_{\mu(\nu,\rho)}-g_{\nu\rho,\mu}=: 2\Gamma_{\mu\nu\rho}
\ee
Here $g^{\mu\rho} g_{\rho\nu}=\delta^\mu_\nu$ defines the inverse metric and $G_{{\sf N}}$ is Newton's constant 
in units such that $\hbar G_{{\sf N}}=\ell_P^2$ is the Planck area. 

We are interested in the quadratic truncation of the corresponding action. We assume sufficient decay of 
$h_{\mu\nu}$ at infinity and integrate by parts over $\mathbb{R}^4$
\be \label{2.4}
G_{{\sf N}} S_{{\sf EH}}=2\int\; d^4x\; ([g^{\mu\rho} |g|^{1/2}]_{,[\mu} \Gamma^\nu_{\nu]\rho}+
|g|^{1/2} g^{\mu\rho}\;\Gamma^\lambda_{\rho[\mu} \Gamma^\nu_{\nu]\lambda}
\ee
We now expand the still exact expression (\ref{2.4}) to second order in $h_{\mu\nu}$. We realise that 
$\Gamma_{\mu\nu\rho}$ is already of first oder and thus just require $g^{\mu\nu}=\eta^{\mu\nu}-h^{\mu\nu},\;
|g|=1+\frac{1}{2} h, h:=h^\mu_\mu$ where all indices are transported with the Minkowksi metric from now on. 
It will also be convenient to introduce $h_\mu:=(h_\mu^\nu)_{,\nu}$. Then simple algebraic 
manipulations reveal the manifestly Lorentz invariant action 
\be \label{2.5}
G_{{\sf N}} S_{{\sf EH}}=\frac{1}{4}\int\; d^4x(D\; L_1+A\; L_2+B\; L_3+C\; L_4)
\ee
where
\be \label{2.6}
L_1:=-h_{\mu\nu,\rho}\; h^{\mu\nu}_{,\sigma}\eta^{\rho\sigma},
L_2:=-h_{,\rho}\; h_{,\sigma}\eta^{\rho\sigma},
L_3:=h^\mu h_\mu,\; 
L_4:= h^\mu h_{,\mu}
\ee
and 
\be \label{2.7}    
D=1, A=-1,\; B=2,\;C=-2
\ee
It is not difficult to check that this action is invariant under 
\be \label{2.8}
\delta h_{\mu\nu}=2\xi_{(\mu,\nu)}
\ee
for any $\xi_\mu$ vanishing at infinity sufficiently fast. These are linearised 
spacetime diffeomorphisms $x^\mu\mapsto \varphi^\mu(x)=x^\mu+\xi^\mu(x)+o(\xi^2)$
for which $g_{\mu\nu}(x)\mapsto (\varphi^\ast g)_{\mu\nu}(x)=
\varphi^\rho_{,\mu}(x) \varphi^\sigma_{,\nu}(x) g_{\rho\sigma}(\varphi(x))=g_{\mu\nu}(x)+2\xi_{(\mu,\nu)}(x)+o(h\cdot \xi,\xi^2)$
with $\xi,h$ considered of linear order. 

We now consider a generic action quadratic in the $h_{\mu\nu,\rho}$ which is Lorentz covariant.
Upon integrations by parts it is not difficult to check that (\ref{2.5}) is the most general 
parametrisation with real valued $A,B,C,D$. Under (\ref{2.8}) the action $S=\int d^4x L$ 
of the Lagrangian 
$L=D L_1+A L_2 + B L_3 + C L_4$ varies according to  
\ba \label{2.9}
\delta S
&=& \int\; d^4x\;( 
-4D[(\Box h^\mu) \xi_\mu]+4A[(\Box h) (\xi^\mu_{,\mu})]+2B[(\Box h^\mu)\xi_\mu-(h^\mu_{,\mu})(\xi^\nu_{,\nu})]
-2C[(h^\mu_{,\mu})(\xi^\nu_{,\nu})+((\Box h) (\xi^\mu_{,\mu})]
)
\nonumber\\
&=& \int\; d^4x\;([(\Box h^\mu) \xi_\mu](-4D+2B)+[(\Box h) (\xi^\mu_{,\mu})](4A-2C)
+[(h^\mu_{,\mu})(\xi^\nu_{,\nu})](-2B-2C)
)
\ea
where several integrations by parts were performed. 

The three terms in (\ref{2.9}) are algebraically 
independent and therefore the action is invariant under {\it all} linearised diffeomorphisms iff
\be \label{2.10} 
B=2D, \; C=-B=-2D, \; A=\frac{C}{2}=-D
\ee
which up to the prefactor $D$ reproduces the quadratic truncation of general relativity (\ref{2.7}). 
This is the quadratically truncated version of Lovelocks theorem \cite{4a} which says that the 
unique diffeomorphism invariant action in four spacetime dimensions not involving higher derivatives 
is the Einstein Hilbert action (plus a possible cosmological constant). In what follows we will 
not violate that theorem because our generalised actions are not invariant under all linear 
spacetime diffeomorphisms. Suppose e.g. that $\xi^\mu$ obeys the Lorentz condition $\xi^\mu_{,\mu}=0$ which is a Lorentz 
invariant restriction. Then the action is invariant iff
\be \label{2.11}
B=2D
\ee
with no restriction on $A,C$. The diffeomorphisms obeying the Lorentz restriction preserve 
the Minkowski metric volume $V(R)=\int_R d^4x \sqrt{|\det(\eta)|}$ to linear order as 
\be \label{2.12}
\delta V(R)=V(\varphi(R))-V(R)=\int_R [d^4\varphi(x)-d^4x]=\int_R d^4x [|\det(\partial\varphi(x)/\partial x)|-1]= 
\int_R d^4x \xi^\mu_{,\mu}
\ee
The volume preserving diffeomorphisms form a sub Lie algebra as 
\be \label{2.13}
[\xi,\tilde{\xi}]^\mu_{,\mu}=(\xi^\nu \tilde{\xi}^\mu_{,\nu}-\tilde{\xi}^\nu \xi^\mu_{,\nu})_{,\mu}=
\xi^\nu \tilde{\xi}^\mu_{,\mu\nu}-\tilde{\xi}^\nu \xi^\mu_{,\mu\nu}=0
\ee

Next consider the variation of action under linearised conformal transformations 
$g_{\mu\nu}(x)\mapsto \Omega^2(x) g_{\mu\nu}(x),\, \Omega^2=1+\psi(x)$ i.e. 
$h_{\mu\nu}(x)\mapsto h_{\mu\nu}(x)+\psi(x) \eta_{\mu\nu}$ implying 
$\delta h=4 \psi, \; \delta h_\mu=\psi_{,\mu}$. Then 
\be \label{2.14}
\delta S=\int\;d^4x\;[2D (\Box h)+8A (\Box h)-2B(h^\mu_{,\mu})-C(h^\mu_{,\mu}+\Box h)]\psi
=\int\;d^4x\;[(2D+8A-C) (\Box h)-2(B+2C)(h^\mu_{,\mu})]\psi
\ee
Hence the action is conformally invariant for 
\be \label{2.15}
C=-\frac{B}{2},\; A=-\frac{2D+B/2}{8}
\ee
For $B=2D$ we obtain $C=-D, A=-3D/8$. 

Thus we obtain {\it four} gauge invariances corresponding 
to either 1. all diffeomorphisms or 2. to volume preserving diffeomorphisms and conformal transformations 
for different values of $A,B,C,D$. We obtain {\it three} gauge invariances for $B=2D$ and generic 
values of $A,C$. We obtain {\it zero} gauge invariances for generic values of $A,B,C$. 
In the case of four diffeomorphism gauge symmetries we 
write $h_{\mu\nu}=h_{\mu\nu}^\perp+2w_{(\mu,\nu)}$ with $h^\perp_{\mu\nu,\rho} \eta^{\nu\rho}=0$. 
and can gauge $w_\mu=0$ by choosing $\xi_\mu=-w_\mu$. Thus we can install the gauge $h_{\mu\nu}=h_{\mu\nu}^\perp$. 
There are residual gauge transformations possible preserving that gauge 
obeying $\Box \xi_\mu+(\xi^\nu_{,\nu})_{,\mu}=0$. This is solved by $\xi_\mu=\phi_\mu^\perp+\phi_{,\mu}$ with 
$\phi^\perp_{\mu,\nu}\eta^{\mu\nu}=\Box\phi_\mu^\perp=\Box\phi=0$ which can be used to gauge fix four additional
metric functions. 
In the case of three diffeomorphism and one conformal gauge symmetries we 
write $h_{\mu\nu}=h_{\mu\nu}^{\perp T}+2w^\perp_{(\mu,\nu)}+(\partial_\mu\partial_\nu-\frac{1}{4}\eta_{\mu\nu}\Box)l+s\eta_{\mu\nu}$ 
with $h^{\perp T}_{\mu\nu,\rho} \eta^{\nu\rho}=h^{\perp T}_{\mu\nu} \eta{\mu\nu}=w^\mu_{\perp,\mu}=0$. 
and can gauge $w_\mu^\perp=s=0$ by choosing $\xi_\mu=-w^\perp_\mu,\; \psi=-s$. Thus we can install
the gauge $h=0, \Box h_\mu=\partial_\mu \partial^\nu h_\nu$.  
There are residual gauge transformations possible 
preserving that gauge obeying $\Box \xi_\mu=0=\xi^\mu_{,\mu}$ but $\psi\equiv 0$. Thus it appears that one can gauge only 
three rather than four additional metric components in this case. In the case with only three diffeomorphism gauge symmetries 
the same decomposition only allows to gauge $w_\mu^\perp=0$ by choosing $\xi_\mu=-w_\mu^\perp$. Thus we can install 
the gauge $\Box h_\mu=\partial_\mu \partial^\nu h_\nu$ and residual gauge transformations must obey 
$\Box \xi_\mu=0=\xi^\mu_{,\mu}$. Thus it appears that again one can gauge only 
three rather than four additional metric components in this case.\\  
\\
This Lagrangean counting of degrees of freedom turns out to be erroneous: In both cases with four 
Lagrangian gauge symmetries we have actually only two propagating degrees of freedom rather than three 
and in the case with three Lagrangian gauge symmetries we have actually only three propagating degrees of freedom 
rather than four. The reason for this to happen is that in the Hamiltonian analysis the 
Lagrangian symmetries correspond to primary constraints. Their dynamical stability triggers secondary constraints
which correspond to some of the residual gauge symmetries. However, the dynamical stability of the 
secondary constraints triggers in general tertiary constraints etc. leading to an enhanced gauge freedom 
depending on how the full set of constraints splits into first and second class. Hence, a reliable 
counting is only possible via the Hamiltonian route using the Dirac algorithm. 

In what follows we fix $D=1$ because for $D\not=0$ we can always renormalise the constants to $D=1$ while 
for $D=0$ we obtain a theory which does not depend on all components of the metric: The action 
would only depend on $h=-f+s,h_0=-\dot{f}+u^a_{,a}, \; h_a=-\dot{u}_a+h_{ab,c}\delta{bc}$ with $a,b,c,..=1,2,3$
and $f=h_{00}, u_a=h_{0a}, s=\delta^{ab} h_{ab}$ i.e. it does not depend on the spatially transverse and trace free 
part $h_{ab}^{\perp T}$ with $\delta^{ab} h_{ab}^{\perp T}=\delta^{bc} h_{ab,c}^{\perp T}=0$ at all. Thus for 
$D=1$ this leaves 
us with a theory space parametrised by $A,B,C$. For generic $A,B,C$ we obtain 10 propagating degrees of freedom.
For the theories of interest with $B=2$ it turns out that there is in fact 
a whole 1-parameter set of theories with only 2 propagating degrees of freedom and a whole 2-parameter 
family of theories with only three propagating degrees of freedom. Anticipating the result, the critical 
parameter function distinguishing between those cases is given by 
\be \label{2.16}        
\kappa:=2A+3[\frac{C}{2}]^2+C+1
\ee
When $\kappa=0$ we obtain 2 propagating degrees of freedom and for $\kappa\not=0$ we obtain 3 propagating degrees of 
freedom. It is easy to check that the values (\ref{2.10}), (\ref{2.15}) with $D=1$ yield $\kappa=0$. However, 
the general root $-2A=3[\frac{C}{2}]^2+C+1$ has no easy interpretation as a theory with four Lagrangean gauge invariances
due to its non-linear dependence on $C$. In the next two sections we will prove those claims.

\section{Legendre transform}
\label{s3}

We set $G_{{\sf N}}=1$ to keep the formulae simple. We decompose the general Lagrangian 
$4 L:=L_1+A L_2 + B L_3 + C L_4$ into terms with temporal and spatial derivatives 
and denote $\dot{f}:=\partial_0 f$ etc. Then transporting spatial indices with $\delta_{ab}$,
using the notation $f^{,a}:=f_{,a}$ etc. and the abbreviations 
\be \label{3.1}
f:=h_{00},\; u_a:= h_{0a}, \; u:=u^a_{,a},\, s:=h^a_a,\, s_a:=h^b_{a,b}\;\;\Rightarrow\;\; h=s-f, h_0=u-\dot{f},\; 
h_a=s_a-\dot{u}_a
\ee
we find
\ba \label{3.2}
L_1 &=& \dot{f}^2-2\dot{u}_a \dot{u}^a+\dot{h}_{ab} \dot{h}^{ab}-h_{\mu\nu,a}\;h^{\mu\nu,a}
\nonumber\\
L_2 &=& (\dot{s}-\dot{f})^2-(s-f)_{,a} (s-f)^{,a}
\nonumber\\
L_3 &=& -(\dot{f}-u)^2+(\dot{u}_a-s_a)(\dot{u}^a-s^a)
\nonumber\\
L_4 &=& -(\dot{f}-u)(\dot{f}-\dot{s})-(\dot{u}^a-s^a)(s-f)_{,a}
\ea
Combining
\ba \label{3.3}
L &=& T-V
\nonumber\\
4 T &=&
\dot{f}^2 \;[1+A-B-C]+\dot{f}\; [(C-2A)\dot{s}+(C+2B)u]+\dot{u_a}\dot{u}^a \;[B-2]
+\dot{u}_a[-2B s_a-C(s-f)_{,a}] 
\nonumber\\
&& +\dot{h}_{ab}\dot{h}^{ab}+\dot{s}^2\; [A]-\dot{s}\; [C u]
\nonumber\\
4V &=&
h_{\mu\nu,a} h^{\mu\nu,a}+A (s-f)_{,a} (s-f)^{,a}+B u^2-B s_a s^a-C s^a(s-f)_{,a}
\ea
We obtain the momenta $p_f, p^a, p^{ab}$ conjugate to $f, u_a, h_{ab}$. Since 
$s=h^a_a$ is not independent of $h_{ab}$ it is convenient to decompose 
$h_{ab}=h^T_{ab}+\frac{1}{3} s \delta_{ab}$ so that $\delta^{ab} h_{ab}^T=0$. Then using the 
identity $\dot{h}_{ab} \dot{h}^{ab}=\dot{h}^T_{ab}\dot{h}^{ab}_T+\frac{1}{3} \dot{s}^2$
\ba \label{3.4}
4 p_f &=& 4\frac{\partial T}{\partial \dot{f}}=2[[1+A-B-C]]\dot{f}+[(C-2A)\dot{s}+(C+2B)u]
\nonumber\\
4 p^a &=& 4\frac{\partial T}{\partial \dot{u}_a}=2 \dot{u}_a [B-2]-2B s_a-C(s-f)_{,a} 
\nonumber\\
4 p^{ab}_T &:=& (\delta_{(c} \delta^b_{d)}-\frac{1}{3} \delta^{ab}\delta_{cd})
4\frac{\partial T}{\partial \dot{h}_{cd}}=2\dot{h}^{ab}_T
\nonumber\\
4 p_s &=& 4\frac{\partial T}{\partial \dot{s}}=2(A+\frac{1}{3})\dot{s}+(C-2A) \dot{f}-C u
\ea
It follows that for generic values of $A,B,C$ we can solve (\ref{3.4}) for the velocities 
$\dot{f},\dot{u}_a,\dot{h}^T_{ab},\dot{s}$ in terms of the momenta. Such a theory describes 
ten propagating degrees of freedom. It is immediately clear 
that this is no longer the case for $B=2$ for which we obtain the primary constraint
\be \label{3.5}
C_a:=p_a+s_a+\frac{1}{4} C(s-f)_{,a}=p_a+s_a^T+[\frac{1}{3}+\frac{C}{4}]s_{,a}-\frac{C}{4} f_{,a},\;
s_a^T:=h^T_{ab,c}\delta^{bc}
\ee
Since we are interested in a theory with at most three propagating degrees of freedom we will focus 
on the case $B=2$ in what follows, leaving the details for $B\not=2$ to the ambitious reader.
Even in the $B=2$ case the further analysis is not trivial as the first and fourth equation in (\ref{3.5})
can be combined into the matrix equation 
\ba \label{3.6}   
\left( \begin{array}{c}
p_f-(1+\frac{C}{4} u) \\
p_s+\frac{C}{4} u
\end{array} \right)
=\frac{1}{4}
\left( \begin{array}{cc}
2(A-C-1) & C-2A \\
C-2A & 2 (A+\frac{1}{3})
\end{array} \right)
\;
\left( \begin{array}{c}
\dot{f} \\
\dot{s}
\end{array} \right)
=: M \; 
\left( \begin{array}{c}
\dot{f} \\
\dot{s}
\end{array} \right)
\ea
Thus we can solve for $\dot{f},\dot{s}$ iff the matrix $M$ in (\ref{3.6}) is non-singular. Its determinant is 
given by
\be \label{3.7} 
d:=\det(4 M)=-\frac{4}{3}\kappa,\;\kappa:=2A + 3(C/2)^2+C+1
\ee
which coincides up to a numerical factor with (\ref{2.16}). Thus for $\kappa\not=0$ we obtain 
only three primary constraints $C_a$ while for $\kappa=0$ we obtain an additional fourth 
primary constraint. We note the identities 
\ba \label{3.8}
2(A-C-1) &=&\kappa-[3(C/2)^2+3(C+1)]=\kappa-\frac{3}{4}(C+2)^2,\;
\nonumber\\
2(A+1/3) &=& \kappa-(3 (C/2)^2+C+1-2/3)=\kappa-\frac{1}{4}(3C^2+4C+4/3)=\kappa-\frac{1}{12}(3C+2)^2,\;
\nonumber\\
2A-C &=& \kappa-(3(C/2)^2+2C+1)=\kappa-\frac{1}{4}(3C+2)(C+2)
\ea
The canonical Hamiltonian is given by 
\be \label{3.9}
H=p_f \dot{f}+p^a \dot{u}_a+p_s\dot{s}+p^{ab}_T \dot{h}^T_{ab}-L
\ee
where as many velocities need to be solved for momenta as possible. 
The further analysis therefore must distinguish between $\kappa=0$ and $\kappa\not=0$.

\subsection{Case $\kappa=0$}
\label{s3.1}

From (\ref{3.6}) we obtain the additional constraint
\be \label{3.10}
C_0=[3C+2][p_f-(1+\frac{C}{4})u)]+[3(C+2)][p_s+\frac{C}{4}u]
\ee
We define the abbreviations 
\ba \label{3.11}
&& K:=3C+2,\; S:=3(C+2), \;N:=K^2+S^2, \; 
\vec{r}:= \left( \begin{array}{c} K \\ S \end{array} \right),\;
\vec{r}_\perp:= \left( \begin{array}{c} -S \\ K \end{array} \right),\;
\vec{v}:= \left( \begin{array}{c} \dot{f} \\ \dot{s} \end{array} \right),\;
\vec{q}:= \left( \begin{array}{c} f \\ s \end{array} \right),\;
\nonumber\\
&& \vec{p}:= \left( \begin{array}{c} p_f \\ p_s \end{array} \right),\;
\vec{p}_0:= \left( \begin{array}{c} -(1+\frac{C}{4}) \\ \frac{C}{4} \end{array} \right),\;
\vec{p}_1:= \left( \begin{array}{c} -\frac{C}{4} \\ \frac{1}{3}+\frac{C}{4} \end{array} \right),\;
\ea
Note that $N=\vec{r}^T \vec{r}>0$ for any real $C$. In terms of those (\ref{3.10}) can be written
\be \label{3.12}
C_0=\vec{r}^T (\vec{p}+u\vec{p}_0),\; C_a=p_a+s_a^T+\vec{p_1}^T\vec{q}_{,a}
\ee
while 
\be \label{3.13}
\vec{r}_\perp^T (\vec{p}+u\vec{p}_0)=-\frac{N}{48} \vec{r}_\perp^T\vec{v}
\ee
which is the combination of velocities that can be solved for.
We combine the contributions to $H$ 
which depend on $\dot{f},\dot{s}$
\ba \label{3.14}
&&\vec{p}^T\vec{v}-[-\frac{1}{96}(K\dot{s}-S\dot{f})^2-u\vec{p_0^T}\vec{v}]
=(\vec{p}+u\vec{p}_0)^T\vec{v}+\frac{1}{96}(K\dot{s}-S\dot{f})^2
\nonumber\\
&=&\frac{1}{N}(\vec{p}+u\vec{p}_0)^T \;(\vec{r} (\vec{r}^T \vec{v})+\vec{r}_\perp (\vec{r}_\perp^T \vec{v})
+\frac{1}{96}(\vec{r}_\perp^T \vec{v})^2
\nonumber\\
&=&\frac{1}{N} (\vec{r}^T \vec{v}) C_0
+\frac{1}{N}(\vec{r}_\perp^T(\vec{p}+u\vec{p}_0)) (\vec{r}_\perp^T \vec{v})
+\frac{1}{96}(\vec{r}_\perp^T \vec{v})^2
\nonumber\\
&=&\frac{1}{N} (\vec{r}^T \vec{v}) C_0
-\frac{24}{N^2}(\vec{r}_\perp^T(\vec{p}+u\vec{p}_0))^2 
\ea
Thus 
\be \label{3.15}
\dot{u}_0:=\frac{1}{N}\vec{r}^T\vec{v}
\ee
is the linear combination of velocities that one cannot solve for.

We combine the contributions to $H$ which depend on $\dot{u}_a$
\be \label{3.16}
p_a\dot{u}^a-[-\dot{u}_a(s_a+\frac{C}{4}(s-f)_{,a})]=\dot{u}^a C_a
\ee
and finally those that depend on $\dot{h}_{ab}^T=2 p^{ab}_T$
\be \label{3.17} 
p^{ab}_T \dot{h}_{ab}^T-[\frac{1}{4} \dot{h}_{ab}^T \dot{h}^{ab}_T]=p^{ab}_T p_{ab}^T
\ee
The final result is 
\be \label{3.18}
H=\dot{u}^\mu\; C_\mu+p^{ab}_T p_{ab}^T-\frac{24}{N^2}(\vec{r}_\perp^T(\vec{p}+u\vec{p}_0))^2 
+V
\ee
where $V$ is defined in (\ref{3.3}) with $B=2, \kappa=0$ understood. Here $\kappa=0$
is solved for $-2A=3 (C/2)^2+C+1$ for general $C$.

\subsection{Case $\kappa\not=0$}
\label{s3.2}

The matrix and its inverse can be written
\ba \label{3.19}
4 M &=& \kappa \;
\left( \begin{array}{cc}
1 & -1 \\
-1 &  1
\end{array} \right)
-\frac{1}{12}\;
\left( \begin{array}{cc}
[3(C+2)]^2 & -3(C+2)(3C+2) \\
-3(C+2)(3C+2) & [3C+2]^2
\end{array} \right)
\;\;
\nonumber\\
\frac{d}{4} M^{-1} &=&
 \kappa \;
\left( \begin{array}{cc}
1 & 1 \\
1 & 1
\end{array} \right)
-\frac{1}{12}\;
\left( \begin{array}{cc}
[3C+2]^2 & 3(C+2)(3C+2) \\
3(C+2)(3C+2) & [3(C+2)]^2
\end{array} \right)
\ea
Thus, using the notation (\ref{3.11}), the Hamiltonian is given by, recalling that $2p^{ab}_T=\dot{h}_{ab}^T$ 
\ba \label{3.20}
H &=& p^{ab}_T \dot{h}^T+p^a\dot{u}_a+\vec{p}^T\vec{v}-
[\frac{1}{4}\dot{h}^{ab}_T \dot{h}^T_{ab}+\frac{1}{2} \vec{v}^T M \vec{v}-u\vec{p}_0^T\vec{v} -\dot{u}_a[s_a+\frac{C}{4}(s-f)_{,a}]-V]  
\\
&=& p^{ab}_T p^T_{ab}+\dot{u}^a C_a+(\vec{p}+u\vec{p}_0)^T\vec{v}-\frac{1}{2} \vec{v}^T M\vec{v}+V
=p^{ab}_T p^T_{ab}+\dot{u}^a C_a+\frac{1}{2}(\vec{p}+u\vec{p}_0)^T M^{-1}(\vec{p}+u\vec{p}_0)+V
\nonumber
\ea

\section{Constraint analysis}
\label{s4}

Also the constraint analysis naturally depends on whether $\kappa$ vanishes of not.

\subsection{Case $\kappa=0$}
\label{s4.1}

In order to investigate the stability of the primary constraints $C_\mu$ we 
write the potential more explicitly
\be \label{4.1} 
4V=f_{,a} f^{,a}-2 u_{a,b} u^{a,b}+h_{ab,c} h^{ab,c}
+A (s-f)_{,a} (s-f)^{,a}+2 u^2-2 s_a s^a-C s^a(s-f)_{,a}
\ee
where $A$ needs to be evaluated at $\kappa=0$. We also need to know the 
Poisson brackets among the primary constraints. Since $C_a$ depends only on 
$p^a, f, s, h_{ab}^T$ and $C_0$ only on $u_a, p_f, p_s$ it is clear that 
$\{C_a(x),C_b(y)\}=\{C_0(x),C_0(y)\}=0$. For test functions $T^a,T^0$ we have 
\ba \label{4.2}
&& \{C_0[T^0],C_a[T^a]\}=\int d^3x \int d^3y T^0(x) T^a(y)
\{[K p_f+S p_s-2(C+1)u](x),[p_a+s_a^T+(\frac{1}{3}+\frac{C}{4})s{_,a}-\frac{C}{4} f_{,a}](y)\}
\nonumber\\
&=&\int d^3x \int d^3y T^0(x) T^a(y)
[\{K p_f(x),-\frac{C}{4} f_{,a}(y)\}
+\{S p_s(x),(\frac{1}{3}+\frac{C}{4})s_{,a}(y)\}
+\{-2(C+1)u(x),p_a(y)\}
]
\nonumber\\
&=&\int d^3x \int d^3y 
[T^0(x) T^a_{,a}(y) K \frac{C}{4}\{p_f(x),f(y)\}
\nonumber\\
&& -T^0(x) T^a_{,a}(y) S (\frac{1}{3}+\frac{C}{4})\{p_s(x),s(y)\}
-T^0_{,b}(x) T^a(y) 2(C+1) \{p_a(y),u^b(x)\}
]
\nonumber\\
&=&\int d^3x 
[T^0 T^a_{,a} (K \frac{C}{4}-S (\frac{1}{3}+\frac{C}{4}))-T^0_{,a} T^a 2(C+1) 
]
\nonumber\\
&=&\int d^3x 
T^0 T^a_{,a} [K \frac{C}{4}-S (\frac{1}{3}+\frac{C}{4}))+2(C+1)] 
=0
\ea
Accordingly the primary constraints have mutually vanishing Poisson brackets among each other. 
Their contribution to the Hamiltonian in the stability analysis of the primary constraints therefore 
drops out. Thus 
\ba \label{4.3}
&& \{\int d^3x H(x),C_c(y)\} 
=\int d^3x 
\{[p^{ab}_T p_{ab}^T-\frac{24}{N^2} (\vec{r}_\perp^T(\vec{p}+u\vec{p}_0))^2 +V](x),[p_c+s_c^T+(\frac{1}{3}+\frac{C}{4})s_{,c}-\frac{C}{4} f_{,c}](y)\}
\nonumber\\
&=& \partial_{y^d}
\int d^3x 
[
\{(p^{ab}_T p_{ab}^T)(x),h_{cd}^T(y)\}
+\delta_{cd}\{-\frac{24}{N^2} (\vec{r}_\perp^T(\vec{p}+u\vec{p}_0))^2(x),((\frac{1}{3}+\frac{C}{4})s-\frac{C}{4} f)(y)\}
]
\nonumber\\
&& +\int d^3x
\{-\frac{24}{N^2} (\vec{r}_\perp^T(\vec{p}+u\vec{p}_0))^2 +V)(x),p_c(y)\}
\nonumber\\
&=& \partial_{y^d}
 [2 p_{cd}^T(y)
-\frac{48}{N^2}\delta_{cd} (\vec{r}_\perp^T(\vec{p}+u\vec{p}_0))(y) (K (\frac{1}{3}+\frac{C}{4})+ S \frac{C}{4})
]
\nonumber\\
&& +\int d^3x
[-\frac{48}{N^2} (\vec{r}_\perp^T(\vec{p}+u\vec{p}_0))(x) (\vec{r}_\perp^T \vec{p}_0) \{u(x),p_c(y)\}
+u(x)\{u((x),p_c(y)\}-u^{a,b}(x) \{u_{a,b}(x),p_c(y)\}
]
\nonumber\\
&=& 
2 p_{cd,d}^T
-\frac{48}{N^2} (\vec{r}_\perp^T(\vec{p}+u\vec{p}_0))_{,c} (K (\frac{1}{3}+\frac{C}{4})+ S \frac{C}{4})
]
\nonumber\\
&& +\int d^3x
[-\frac{48}{N^2} (\vec{r}_\perp^T(\vec{p}+u\vec{p}_0))_{,d}(x) (\vec{r}_\perp^T \vec{p}_0) \{p_c(y),u_d(x)\}
+u_{,d}(x)\{p_c(y),u_d(x)\}-(\Delta u^a)(x) \{p_c(y),u_a(x)\}
]
\nonumber\\
&=& 
2 p_{cd,d}^T
-\frac{48}{N^2}(\vec{r}_\perp^T(\vec{p}+u\vec{p}_0))_{,c} (K (\frac{1}{3}+\frac{C}{4})+ S \frac{C}{4}+(\vec{r}_\perp^T \vec{p}_0))
+u_{,c}-\Delta u_c
\nonumber\\
&=& 
2 p_{cd,d}^T
-\frac{48}{N^2}(\vec{r}_\perp^T(\vec{p}+u\vec{p}_0))_{,c} \frac{N}{6}
+u_{,c}-\Delta u_c
\nonumber\\
&=& 
2 p_{cd,d}^T+u_{,c}-\Delta u_c
-\frac{8}{N}(\vec{r}_\perp^T(\vec{p}+u\vec{p}_0))_{,c} 
\nonumber\\
&=:& Z_c
\ea
Since $C_0$ does not depend on $h_{ab}^T$ the contribution from $p^{ab}_T$ in $H$ drops out in
the following computation as well as the contribution from $\vec{r}^T(\vec{p}+u\vec{p}_0)$ which 
like $C_0$ only depends on $p_f,p_s,u_a$. We also use 
$h_{ab,c}h^{ab,c}=h^T_{ab,c}h_T^{ab,c}+\frac{1}{3} s_{,a} s^{,a}$ and 
$s_a=s_a^T+\frac{1}{3}s_{,a}$
\ba \label{4.4}
&& \{\int d^3x H(x),C_0(y)\} 
=\int d^3x 
\{V(x),[K p_f+S p_s-2(C+1)u](y)\}=-\int d^3x 
\{[K p_f+S p_s](y),V(x)\}
\nonumber\\
&=& -\frac{1}{4}\int d^3x 
\{[K p_f+S p_s](y),
f_{,a} f^{,a}+\frac{1}{3}s_{,a} s^{,a}
+A (s-f)_{,a} (s-f)^{,a}-2 (s^T_a+\frac{1}{3} s_{,a}) (s^a_T+\frac{1}{3} s^{,a})
\nonumber\\
&& -C (s^a_T+\frac{1}{3}s^{,a})(s-f)_{,a}](x)\}
\nonumber\\
&=& -\frac{K}{4}\int d^3x 
\{p_f(y),
[f_{,a} f^{,a}+
+A (f-s)_{,a} (f-s)^{,a}+C (s^a_T+\frac{1}{3}s^{,a})(f-s)_{,a}](x)\}
\nonumber\\
&& -\frac{S}{4}\int d^3x 
\{p_s(y),[\frac{1}{3}s_{,a} s^{,a}
+A (s-f)_{,a} (s-f)^{,a}-2 (s^T_a+\frac{1}{3} s_{,a}) (s^a_T+\frac{1}{3} s^{,a})-C (s^a_T+\frac{1}{3}s^{,a})(s-f)_{,a}](x)\}
\nonumber\\
&=& -\frac{K}{4}[-2 \Delta f
-2 A \Delta (f-s)-C s^a_{,a}]
-\frac{S}{4}
[-\frac{2}{3} \Delta s
-2A \Delta(s-f)+\frac{4}{3} s^a_{,a}  
+\frac{1}{3} C \Delta(s-f)+C s^a_{,a}]
\nonumber\\
&=& \frac{K}{4}[2 \Delta f
2 A \Delta (f-s)+C s^a_{,a}]
+\frac{S}{4}
[\frac{2}{3} \Delta s
+2A \Delta(s-f)-\frac{4}{3} s^a_{,a}  
-\frac{1}{3} C \Delta(s-f)-C s^a_{,a}]
\nonumber\\
&=:& \tilde{Z}_0
\ea
Hence we obtain four secondary constraints $Z_\mu$ for generic $C$. 

Since $Z_a$ depends only on $p^{ab}, p_f, u_a$ and $Z_0$ depends only on $h_{ab},f$ it
follows immediately that $\{Z_a(x),Z_b(y)\}=\{Z_0(x),Z_0(y)\}=0$. In order to 
compute the remaining Poisson brackets among all presently known constraints we collect the coefficients 
of $\Delta f, \Delta s, s^a_{T,a}$ in $Z_0$
\ba \label{4.5}   
&& 4 \tilde{Z}_0=(\Delta f) [K(2+2A)+S(-2A+C/3)]
+(\Delta s) [K(-2A+C/3)]+S(2/3+2A-4/9-2/3 C)]
\nonumber\\
&& +s^a_{T,a} [K C+S((-4/3-C))]
= \frac{4}{3}(C+1)[S(\Delta f)-K(\Delta s)-6 s^a_{T,a}]=:\frac{4}{3}(C+1)\;{Z}_0
%
\ea
where we have used $\kappa=0$ to simplify the expression.
Accordingly, for $C=-1$ we have $Z_0\equiv0$, there are only three secondary constraints while for $C\not=-1$ we have four 
secondary constraints. The subsequent discussion must therefore distinguish between these two subcases. 

\subsubsection{Case $C=-1$}
\label{s4.1.1}

Comparing with (\ref{2.15}) we see that this corresponds for $D=1,B=2$ to the case of 
the action with three diffeomorphism and one conformal gauge symmetry. We can 
simplify the constraints $C_a,C_0,Z_a$ using $K=-1, S=3, N=10$ and $p_{ab}=p_{ab}^T+\delta_{ab} p_s$
which follows from the symplectic structure 
\be \label{4.7}
p^{ab}\delta h_{ab}=p^{ab} \delta(h^T_{ab}+\frac{1}{3}\delta_{ab} s)=p^{ab}_T (\delta h^T_{ab})+p_s (\delta s),\; p_s=\frac{1}{3}\delta_{ab} p^{ab},\;
p_{ab}=p_{ab}^T+p_s \delta_{ab}
\ee
which yields
\ba \label{4.6}
C_a &=& p_a+s_a-\frac{1}{4}(s-f)_{,a},\;C_0=3p_s-p_f
\\
Z_a &=& 2p^T_{ab,b}+u_{,a}-\Delta u_a-\frac{8}{10}(-3,-1)\cdot(p_f-3/4 u,p_s-1/4 u)_{,a}^T
=2p_{ab,b}-2 p_{s,a}+u_{,a}-\Delta u_a
\nonumber\\
&&-\frac{4}{5}[-3 p_f -p_s+\frac{5}{2} u]_{,a}
= 2p_{ab,b}-(u_{,a}+\Delta u_a)+\frac{1}{5}[12 p_f -6p_s]_{,a}
=2p_{ab,b}-(u_{,a}+\Delta u_a)+2 p_{f,a}
\nonumber
\ea
where in the last step we used $C_0=0$. Clearly $\{Z_a(x),Z_b(y)\}=\{C_0(x),Z_b(y)\}=0$. 
With test functions $T^a, \hat{T}^b$
\ba \label{4.7a}
&&
\{C_a(T^a),Z_b(\hat{T}^b)\}=\int d^3x \int d^3y T^a(x) \hat{T}^b(y) \{[p_a+s_a-\frac{1}{4}(s-f)_{,a}](x),[2p_{bc,c}-(u_{,b}+\Delta u_b)+2 p_{f,b}](y)\}
\nonumber\\
&=& 
\int d^3x \int d^3y T^a(x) \hat{T}^b(y)
(
\{p_a(x),-(u_{,b}+\Delta u_b)(y)\}-2\{p_{bc,c}(y),(s_a-\frac{1}{4} s_{,a})(x)\}-2\{p_{f,b}(y),\frac{1}{4} f_{,a}(x)\}
)
\nonumber\\
&=& 
\int d^3x \int d^3y 
(
-T^a(x) (\hat{T}^b_{,bc}+\delta_{bc} \Delta \hat{T}^b)(y)\;\{p_a(x),u_c(y)\}
-2 (T^a_{,d}-\frac{1}{4} T^e_{,e}\delta_{ad})(x) \hat{T}^b_{,c}(y)\; \{p_{bc}(y),h_{ad}(x)\}
\nonumber\\
&& -\frac{1}{2} T^a_{,a}(x) \hat{T}^b_{,b}(y) \;\{p_f(y),f(x)\}
)
\nonumber\\
&=& 
-\int d^3x 
(
T^a (\hat{T}^b_{,ba}+\Delta \hat{T}^a)
+2 (T^a_{,d}-\frac{1}{4} T^e_{,e}\delta_{ad})\hat{T}^b_{,c} \delta^b_{(a} \delta^c_{d)}+\frac{1}{2} T^a_{,a} \hat{T}^b_{,b}
)
\nonumber\\
&=& 
-\int d^3x 
(
-T^a_{,a}\hat{T}^b_{,b}+T_a \Delta \hat{T}^a)
+(T^a_{,d}-\frac{1}{4} T^e_{,e}\delta_{ad})\hat{T}^b_{,c} (\delta^b_a \delta^c_d+\delta^b_d \delta^c_a)
+\frac{1}{2} T^a_{,a} \hat{T}^b_{,b}
)
\nonumber\\
&=& 
-\int d^3x 
(
-\frac{1}{2} T^a_{,a}\hat{T}^b_{,b}+T_a \Delta \hat{T}^a)
+(T^a_{,d}-\frac{1}{4} T^e_{,e}\delta_{ad})(\hat{T}^a_{,d}+\hat{T}^d_{,a})
)
\nonumber\\
&=& 
-\int d^3x 
(
-\frac{1}{2} T^a_{,a}\hat{T}^b_{,b}+T_a \Delta \hat{T}^a)
+(-T^a \Delta \hat{T}_a-\frac{1}{4} T^a_{,a}\hat{T}^b_{,b}
+(1-\frac{1}{4} T^a_{,a} \hat{T}^b_{,b}
)
\nonumber\\
&=& 0
\ea
where we integrated by parts several times. The bracket $\{C_0(x),Z_a(y)\}=0$ vanishes trivially because 
the constraints depend on mutually exclusive momentum and configuration degrees of freedom respectively. 
Thus all seven constraints $C_\mu, Z_a$ found so far are 
in involution.

We ask for the stability of $Z_a$. The contribution to $H$ from $\dot{u}^\mu$ drops out as does the 
contribution from $p_{ab}^T p^{ab}_T, (\vec{r}_\perp^T(\vec{p}+\vec{p}_0 u))^2$ because $Z_a$ only depends on 
$p_{ab}, p_f,u$. Hence only the potential in $H$ contributes which means that the contribution from $u_a$ in 
$Z_a$ drops out
\ba \label{4.8}
&& \{\int d^3x H(x), Z_a(y)\}=-\int d^3x \{[2 p_{ab,b}+2p_{f,a}-(\Delta u_a+u_{,a})](y), V(x)\}
\nonumber\\
&=& -\frac{2}{4}
\int d^3x \{[p_{ab,b}+p_{f,a}](y), 
[h_{cd,e} h^{cd,e}+f_{,c} f^{,c}+
+A (s-f)_{,c} (s-f)^{,c}-2 s^c s_c-C s^c (s-f)_{,c}](x)\}
\nonumber\\
&=& -\frac{1}{2}\partial_{y^b}
\int d^3x \{[p_{ab}+\delta_{ab} p_f](y),
[h_{cd,e} h^{cd,e}+f_{,c} f^{,c}
+A (s-f)_{,c} (s-f)^{,c}-2 s^c s_c-C s^c (s-f)_{,c}](x)\}
\nonumber\\
&=& -\frac{1}{2}\partial_{y^b}
\int d^3x 
(2h^{cd,e}\{p_{ab}(y),h_{cd,e}(x)\}
+[2 A (s-f)_{,c}  -C s^c](x) \;\{p_{ab}(y),s_{,c}(x)\}
\nonumber\\
&& +[-4 s^c-C (s-f)_{,c}](x) \{p_{ab}(y),s_c(x)\} 
)
\nonumber\\
&& -\frac{1}{2}\partial_{y^a}
\int d^3x 
(
[2 f_{,c}+2A(f-s)_{,c}+C s^c](x) \{p_f(y),f_{,c}(x)\}
)
\nonumber\\
&=& -\frac{1}{2}\partial_{y^b}
\int d^3x 
(-2\Delta h_{cd} \{p_{ab}(y),h_{cd}(x)\}
+[-2 A \Delta (s-f)  +C s^c_{,c}](x) \;\{p_{ab}(y),h_{de}(x)\}\delta^{de}
\nonumber\\
&&
+[4 s^c+C (s-f)_{,c}]_{,d}(x) \{p_{ab}(y),h_{cd}(x)\} 
)
\nonumber\\
&& -\frac{1}{2}\partial_{y^a}
\int d^3x 
(
[-2 \Delta f-2A \Delta (f-s)-C s^c_{,c}](x) \{p_f(y),f(x)\}
)
\nonumber\\
&=& -\frac{1}{2}\partial_b
(-2\Delta h_{ab}
+[-2 A \Delta (s-f)  +C s^c_{,c}] \delta_{ab}
+[4 s^c+C (s-f)_{,c}]_{,d}(x) \delta_{(a}^c \delta_{b)}^d
)
\nonumber\\
&& -\frac{1}{2}\partial_a
(
[-2 \Delta f-2A \Delta (f-s)-C s^c_{,c}]
)
\nonumber\\
&=& -\frac{1}{2}
(-2 \Delta s_a 
+[-2 A \Delta (s-f)  +C s^b_{,b}]_{,a} 
+[[4 s_{(a}+C (s-f)_{,(a}]_{,b)}]_{,b}
)
\nonumber\\
&& -\frac{1}{2}
[-2 \Delta f-2A \Delta (f-s)-C s^b_{,b}]_{,a}
\nonumber\\
&=& -\frac{1}{2}
(-2\Delta s_a
+[-2 A \Delta (s-f)  +C s^b_{,b} -2 \Delta f-2A \Delta (f-s)-C s^b_{,b}]_{,a} 
+[2 \Delta s_a+2(s^b_{,b})_{,a}+C \Delta (s-f)_{,a}]
)
\nonumber\\
&=& \frac{1}{2} [2 \Delta f - 2s^b_{,b}-C \Delta (s-f)]_{,a}=\frac{1}{2} [(C+2)\Delta f-2s^b_{T,b}-(C+2/3)\Delta s]_{,a}
\nonumber\\
&=& \frac{1}{6}[S \Delta f-K\Delta s-6 s^b_{T,b}]_{,a} =\frac{1}{6}\;Z_{0,a}
\ea
We actually never used that $\kappa=0,C=-1$ and in the last step we recalled (\ref{4.5}).
Hence stability of $Z_a$ for $C=-1$ triggers a tertiary constraint ${Z}_0$ for $C=-1$ 

It follows that for all values of $C$ the constraint $Z_0$ appears: 
For $C\not=-1$ as a secondary constraint and for $C=-1$ as a tertiary constraint. 
Now we must check the stability of $Z_0$ for $C=-1$. As we need to do this anyway for 
all $C$, we will automatically cover this step with the next subsection.

\subsubsection{Case $C\not=-1$}
\label{s4.1.2}

We will use the constraint set $C_\mu,Z_\mu$. We already showed that the $C_\mu$ are in involution.
The constraints $C_a$ involve $f,p_a,h_{ab}$, the constraints $C_0$ involve $p_f,u_a,p_s$,
the constraints $Z_a$ involve $p_f,u_a,p^{ab}$ and the constraints $Z_0$ involve $f,h_{ab}$. 
Thus it is clear that $\{Z_a(x).Z_b(y)\}=\{Z_0(x),Z_0(y)\}=\{C_a(x),Z_0(y)\}=\{C_0(x),Z_b(y)\}=0$. 
Thus the brackets left over to check are $\{Z_a(x),Z_0(y)\},\{C_a(x),Z_b(y)\},\{C_0(x),Z_0(y)\}$. 
It is convenient to note that
\be \label{4.9} 
Z_0=-(\vec{r}_\perp^T \Delta\vec{q}+6 s^a_{T,a}),\; \vec{q}:=(f,s)^T
\ee
and that 
\be \label{4.10}
\{p^{ab}_T(x),h_{cd}^T(y)\}
=(\delta_{(c}^a \delta_{d)}^b-\frac{1}{3}\delta_{cd}\delta^{ab})\delta(x,y)
\ee
With test functions $T^\mu, \hat{T}^\mu$  we begin with 
\ba \label{4.11}
&& \{Z_a(T^a),Z_0(T^0)\}=\int d^3x \int d^3y T^a(x) T^0(y) 
\{[2 p_{ab,b}^T+u_{,a}-\Delta u_a
-\frac{8}{N}(\vec{r}_\perp^T(\vec{p}+u\vec{p}_0))_{,a}](x), -[\vec{r}_\perp^T \Delta\vec{q}+6 s^c_{T,c}](y)\} 
\nonumber\\
&=& 
-\int d^3x \int d^3y T^a(x) T^0(y) 
(\{2 p_{ab,b}^T(x), 6 s^c_{T,c}(y)\}+\{-\frac{8}{N}(\vec{r}_\perp^T\vec{p})_{,a}(x),()\vec{r}_\perp^T \Delta\vec{q})(y)\}
)
\nonumber\\
&=& 
-\int d^3x \int d^3y 
(
-12 T^a_{,b}(x) T^0_{,cd}(y) \{p_{ab}^T(x),h^T_{cd}(y)\}+\frac{8}{N} T^a_{,a}(x) (\Delta T^0)(y) \{(\vec{r}_\perp^T\vec{p})(x),(\vec{r}_\perp^T\vec{q})(y)\}
)
\nonumber\\
&=& 
-\int d^3x 
(
-12 T^a_{,b} T^0_{,cd} (\delta^a_{(c} \delta^b_{d)}-\frac{1}{3}\delta^{ab}\delta_{cd})
+\frac{8}{N} T^a_{,a} (\Delta T^0) (\vec{r}_\perp^T \vec{r}_\perp)
)
\nonumber\\
&=& 
-\int d^3x 
(
-12 T^{a,b} (T^0_{,ab}-\frac{1}{3}\delta_{ab} (\Delta T_0)) 
+8 T^a_{,a} (\Delta T^0) 
)
\nonumber\\
&=& 
-\int d^3x \, T^a_{,a} (\Delta T^0)
(
-12 (1-\frac{1}{3})+8 
)
\nonumber\\
&=& 0
\ea
where we noted that all $u_a$ contributions drop out and integrated by parts several times.

Next 
\ba\label{4.12}
&& \{Z_a(T^a),C_b(\hat{T}^b)\}=\int d^3x \int d^3y T^a(x) \hat{T}^b(y) 
\nonumber\\
&&
\{[2 p_{ac,c}^T+u_{,a}-\Delta u_a-\frac{8}{N}(\vec{r}_\perp^T(\vec{p}+u\vec{p}_0))_{,a}](x), [p_b+s^T_b+(\vec{p}_1^T \vec{q)_{,b}}](y)\} 
\nonumber\\
&=&
\int d^3x \int d^3y T^a(x) \hat{T}^b(y) 
(
2 \{p_{ac,c}^T(x), s_b^T(y)\}
+\{[u_{,a}-\Delta u_a](x),p_b(y)\}
\nonumber\\
&&
-\frac{8}{N}\{[(\vec{r}_\perp^T \vec{p})_{,a}](x),(\vec{p}_1^T \vec{q}_{,b})(y)\}
-\frac{8}{N}(\vec{r}_\perp^T \vec{p}_0)  \{u_{,a}](x), p_b(y)\}
)
\nonumber\\
&=&
\int d^3x \int d^3y 
(
2 T^a_{,c}(x) \hat{T}^b_{,d}(y)\{p_{ac}^T(x), h_{bd}^T(y)\}
+[T^a_{,ac}-\delta_{ac} \Delta T^a](x) \hat{T}^b(y) \{[u_c(x),p_b(y)\}
\nonumber\\
&&
-\frac{8}{N}  T^a_{,a}(x) \hat{T}^b_{,b}(y) \{(\vec{r}_\perp^T \vec{p})(x),(\vec{p}_1^T \vec{q})(y)\}
-\frac{8}{N}(\vec{r}_\perp^T \vec{p}_0)  T^a_{,ac}(x) \hat{T}^b(y) \{u_c(x), p_b(y)\}
)
\nonumber\\
&=&
\int d^3x  
(
2 T^a_{,c} \hat{T}^b_{,d} (\delta_{(a}^b \delta_{c)}^d-\frac{1}{3}\delta_{ac}\delta^{bd})
-[T^a_{,ab}-\delta_{ab} \Delta T^a] \hat{T}^b
-\frac{8}{N}  T^a_{,a} \hat{T}^b_{,b} (\vec{r}_\perp^T\vec{p}_1)
+\frac{8}{N}(\vec{r}_\perp^T \vec{p}_0)  T^a_{,ab} \hat{T}^b 
)
\nonumber\\
&=&
\int d^3x  
(
T^a_{,c} (\hat{T}^a_{,c}+\hat{T}^c_{,a}-\frac{2}{3}\delta_{ac}\hat{T}^b_{,b})
+[T^a_{,a} \hat{T}^b_{,b}+T^a \Delta \hat{T}_a]
-\frac{8}{N}  T^a_{,a} \hat{T}^b_{,b} [(\vec{r}_\perp^T\vec{p}_1)+(\vec{r}_\perp^T \vec{p}_0)]
 )
\nonumber\\
&=&
\int d^3x  
(
[-T^a(\Delta \hat{T}_a)+\frac{1}{3} T^a_{,a} \hat{T}^b_{,b}
+[T^a_{,a} \hat{T}^b_{,b}+T^a \Delta \hat{T}_a]
-\frac{8}{N}  T^a_{,a} \hat{T}^b_{,b} [\vec{r}_\perp^T(\vec{p}_0+\vec{p}_1)]
 )
\nonumber\\
&=&
\int d^3x  T^a_{,a} \hat{T}^b_{,b}
(\frac{4}{3}-\frac{8}{N} [\vec{r}_\perp^T(\vec{p}_0+\vec{p}_1)]
\nonumber\\
&=&
\int d^3x  T^a_{,a} \hat{T}^b_{,b}
(\frac{4}{3}-\frac{8}{N} \frac{N}{6})
\nonumber\\
&=& 0
\ea
where we noted the identity 
\be \label{4.13}
\vec{p}_0+\vec{p}_1=\frac{1}{6} \vec{r}_\perp
\ee
Finally
\ba\label{4.14}
&& \{C_0(T^0),Z_0(\hat{T}^0)\}=\int d^3x \int d^3y T^0(x) \hat{T}^0(y) 
\{[\vec{r}^T(\vec{p}+u\vec{p}_0](x), -[\vec{r}_\perp^T \Delta\vec{q}+6 s^a_{T,a}](y)\}
\nonumber\\
&=&
-\int d^3x \int d^3y T^0(x) (\Delta \hat{T})^0(y) 
\{[\vec{r}^T(\vec{p}](x), -[\vec{r}_\perp^T \vec{q}](y)\}
\nonumber\\
&=&
-\int d^3x  T^0 (\Delta \hat{T})^0 [\vec{r}^T \vec{r}_\perp^T] 
\nonumber\\
&=& 0
\ea
Thus all constraints found so far are involution and the contribution from $C_\nu$ in $H$ 
drops out in the subsequent stability analysis of the $Z_\mu$. 

We again first simplify $Z_a$ using $C_0=0$. For general $C$
\ba \label{4.15}
Z_a &=&2p_{ab,b}-2p_{s,a}+u_{,a}-\Delta u_2-\frac{8}{N}(-S p_{f,a}+K p_{s,a}+(S(1+\frac{C}{4})+K\frac{C}{4})u_{,a}
\\
&=& 2p_{ab,b}+u_{,a}-\Delta u_a-(2+\frac{8 K}{N})p_{s,a}+\frac{8S}{N} p_{f,a}-\frac{8}{N}(S(1+\frac{C}{4})+K\frac{C}{4})u_{,a}
\nonumber
\ea
If $S=0$ i.e. $C=-2$ then $K=-4,N=16$ and 
$C_0=-4p_f+2u=0$ implies $u=2 p_f$. Then the terms involving $p_s, p_f$ vanish and  
\be \label{4.16}
Z_a=2p_{ab,b}+u_{,a}-\Delta u_a-u_{,a}=2p_{ab,b}+2p_{f,a}-(u_{,a}+\Delta u_a)
\ee
If $S\not=0$ we substitute $p_s=(2(C+1)u-K p_f))/S$ and obtain the equivalent constraint
\be \label{4.17}
Z_a=2p_{ab,b}+u_{,a}-\Delta u_a+[\frac{8S}{N}+(2+\frac{8 K}{N})\frac{K}{S}]p_{f,a}-[(2+\frac{8 K}{N})\frac{2(C+1)}{S}+\frac{8}{N}(S(1+\frac{C}{4})+K\frac{C}{4})]u_{,a}
\ee
It is not difficult to check that the first and second square bracket in fact equal $\pm 2$ respectively. Thus 
in fact for general $C$
\be \label{4.18}
Z_a=2p_{ab,b}+2p_{f,a}-(u_{,a}+\Delta u_a)
\ee
Since the calculation (\ref{4.8}) did not use any particular value for $C,A$ in $H$ while 
the form (\ref{4.18}) was used we can copy the result and find 
\be \label{4.19}
\{\int d^3x H(x),Z_a(y)\}=\frac{1}{6} Z_{0,a}
\ee
which means that $Z_a$ is already stabilised. We are left with 
\ba \label{4.20}
&& \{\int d^3x H(x),Z_0(y)\}=-\int d^3x \{[p^T_{ab} p^{ab}_T-\frac{24}{N^2}(\vec{r}_\perp^T(\vec{p}+u\vec{p}_0))^2](x),[\vec{r}_\perp^T\vec{q}-6 s^c_{T,c}](y)\}
\nonumber\\
&=& 12 \partial_{y^c}\partial_{y^d} \int d^3x p_{ab}^T(x) \{p^{ab}_T(x),h^T_{cd}(y)\}
+\frac{48}{N^2}\Delta_y \int d^3x (\vec{r}_\perp^T(\vec{p}+u\vec{p_0}) \{(\vec{r}_\perp^T(\vec{p})(x),(\vec{r}_\perp^T\vec{q})(y)\}
\nonumber\\
&=& 6 (2 p^{ab}_{T,ab}+\frac{8}{N}\Delta (\vec{r}_\perp^T(\vec{p}+u\vec{p_0})
\nonumber\\
&=& 6 [2 p^{ab}_{T,b}+u_{,a}-\Delta u_a+\frac{8}{N} (\vec{r}_\perp^T(\vec{p}+u\vec{p_0})_{,a}]_{,a}
\nonumber\\
&=& 6 Z^a_{,a}
\ea
which means that also $Z_0$ is already stabilised.

In conclusion, we find eight first class constraints for all values of $C$ when $\kappa=0$,
four of which are primary and four of which are secondary when $C\not=-1$ while there are 
four primary, three secondary and one tertiary when $C=-1$. For all values of $C$ 
the theory has only two propagating degrees of freedom. 

\subsection{Case $\kappa\not=0$}
\label{s4.2}

Again we write the primary constraint as 
\be \label{4.21}
C_a=p_a+s_a^T+\vec{p}_1^T\vec{q}_{,a}
\ee
to investigate its stability 
\ba \label{4.22}
&& \{\int d^3x H(x),C_a(y)\}
=\int d^3x 
(
\{[p_{bc}^T p^{bc}_T](x),s_a^T(y)\}
+\frac{1}{2}\{[(\vec{p}+u\vec{p}_0)^T M^{-1}(\vec{p}+u\vec{p}_0)](x),(\vec{p}_1^T \vec{q})_{,a}(y)\}
\nonumber\\
&&
-\{p_a(y),[\frac{1}{2}\{[(\vec{p}+u\vec{p}_0)^T M^{-1}(\vec{p}+u\vec{p}_0)](x)+\frac{1}{2}(u^2-u_{b,c}u^{b,c})](x)\}
)
\nonumber\\
&=& 
2 \partial_{y^d}\int d^3x p_{bc}^T(x) \{p^{bc}_T(x),h_{ad}^T(y)\}
+\partial_{y^a}\int d^3x [M^{-1}(\vec{p}+u\vec{p}_0)]^T \vec{p}_1](x) \delta(x,y) 
\nonumber\\
&&
-\int d^3x [M^{-1}(\vec{p}+u\vec{p}_0)]^T \vec{p}_0](x) \{p_a(y),u^c_{,c}(x)\}
-\int d^3x [u(x) \{p_a(y),u^c_{,c}(x)\}-u^{b,c}(x) \{p_a(y),u_{b,c}(x)\}
\nonumber\\
&=& 
2 p_{ab,b}^T 
[M^{-1}(\vec{p}+u\vec{p}_0)]^T \vec{p}_1]_{,a}  
+[M^{-1}(\vec{p}+u\vec{p}_0)]^T \vec{p}_0]_{,a} 
+u_{,a}-\Delta u_a
\nonumber\\
&=& 
2 p_{ab,b}^T 
[(\vec{p}+u\vec{p}_0)]^T M^{-1}(\vec{p}_0+\vec{p}_1)]_{,a}  
+u_{,a}-\Delta u_a
\ea
where we used that $M,M^{-1}$ are symmetric matrices.
We have 
\be \label{4.22a}
\vec{p}_2:=\vec{p}_0+\vec{p}_1=(-1-\frac{C}{2},\frac{1}{3}+\frac{C}{2})^T=\frac{1}{6}(-3(C+2),3C+2)=\frac{1}{6} \vec{r}_\perp
\ee
The vector $\vec{r}_\perp$ is a zero eigenvector of the second matrix in (\ref{3.19}). Hence 
\be \label{4.23}
(\vec{p}+u\vec{p}_0) M^{-1} \vec{p}_2=\frac{4\kappa}{6 d} (K-S) [(1,1)\cdot (\vec{p}+u\vec{p}_0)]
=\frac{-16\kappa}{6 d}(p_f+p_s-u)=2(p_f+p_s-u)
\ee
and $Z_a$ can be written in a way independent of $C$ using $p_{ab,b}=p^T_{ab,b}+p_{s,a}$
\be \label{4.24}
Z_a=2p_{ab,b}+2 p_{f,a}-(u_{,a}+\Delta u_a)
\ee
We see that the primary secondary constraint $C_a$ and secondary constraint $Z_a$ are 
actually independent of the parameter $A$ and $Z_a$ is independent of the parameter $C$ as well. 
Clearly $\{C_a(x),C_b(y)\}=0=\{Z_a(x),Z_b(y)\}$ as $C_a$ depends only on $p_a, f, h_{ab}$ and 
$Z_a$ only on $p_f,p_{ab}, u_a$. The Poisson bracket $\{C_a(x),Z_b(y)\}$ has been calculated in (\ref{4.7})
only for the value $C=-1$ so we must generalise it here to general $C$ 
\ba \label{4.25}
&&
\{C_a(T^a),Z_b(\hat{T}^b)\}=\int d^3x \int d^3y T^a(x) \hat{T}^b(y) \{[p_a+s_a+\frac{C}{4}(s-f)_{,a}](x),[2p_{bc,c}-(u_{,b}+\Delta u_b)+2 p_{f,b}](y)\}
\nonumber\\
&=& 
\int d^3x \int d^3y T^a(x) \hat{T}^b(y)
(
\{p_a(x),-(u_{,b}+\Delta u_b)(y)\}-2\{p_{bc,c}(y),(s_a+\frac{C}{4} s_{,a})(x)\}-2\{p_{f,b}(y),-\frac{C}{4} f_{,a}(x)\}
)
\nonumber\\
&=& 
\int d^3x \int d^3y 
(
-T^a(x) (\hat{T}^b_{,bc}+\delta_{bc} \Delta \hat{T}^b)(y)\;\{p_a(x),u_c(y)\}
-2 (T^a_{,d}+\frac{C}{4} T^e_{,e}\delta_{ad})(x) \hat{T}^b_{,c}(y)\; \{p_{bc}(y),h_{ad}(x)\}
\nonumber\\
&&
+\frac{C}{2} T^a_{,a}(x) \hat{T}^b_{,b}(y) \;\{p_f(y),f(x)\}
)
\nonumber\\
&=& 
-\int d^3x 
(
T^a (\hat{T}^b_{,ba}+\Delta \hat{T}^a)
+2 (T^a_{,d}+\frac{C}{4} T^e_{,e}\delta_{ad})\hat{T}^b_{,c} \delta^b_{(a)} \delta^c_{d)}-\frac{C}{2} T^a_{,a} \hat{T}^b_{,b}
)
\nonumber\\
&=& 
-\int d^3x 
(
-T^a_{,a}\hat{T}^b_{,b}+T_a \Delta \hat{T}^a)
+(T^a_{,d}+\frac{C}{4} T^e_{,e}\delta_{ad})\hat{T}^b_{,c} (\delta^b_a \delta^c_d+\delta^b_d \delta^c_a)
-\frac{C}{2} T^a_{,a} \hat{T}^b_{,b}
)
\nonumber\\
&=& 
-\int d^3x 
(
-(1+\frac{C}{2} T^a_{,a}\hat{T}^b_{,b}+T_a \Delta \hat{T}^a)
+(T^a_{,d}+\frac{C}{4} T^e_{,e}\delta_{ad})(\hat{T}^a_{,d}+\hat{T}^d_{,a})
)
\nonumber\\
&=& 
-\int d^3x 
(
-(1+\frac{C}{2}) T^a_{,a}\hat{T}^b_{,b}+T_a \Delta \hat{T}^a)
+(-T^a \Delta \hat{T}_a+\frac{C}{4} T^a_{,a}\hat{T}^b_{,b}
+(1+\frac{C}{4} T^a_{,a} \hat{T}^b_{,b}
)
\nonumber\\
&=& 0
\ea
Thus all six constraints found so far are involution.

We next investigate the stability of $Z_a$. 
The part of $H$ which involves $C_a$ drops out as was just demonstrated. The part of $H$ 
which involves $p_{ab}, p_f, u$ drops out because also $Z_a$ only depends on $p_{ab}, p_f, u$. 
Therefore the only contribution from $H$ that contributes is the potential. 
However, that calculation was already performed in (\ref{4.8}) because 
there we did not specify $C,A$ in $H$ but used $Z_a$ in the form (\ref{4.24}). Hence again 
\be \label{4.26}
\{\int d^3x H(x),Z_a(y)\}=\frac{1}{6} Z_{0,a}, \; Z_0=-[\vec{r}_\perp^T \Delta\vec{q}+6 s^a_{T,a}]
\ee
Since $Z_0$ just depends on $h_{ab},f$ it follows immediately that $\{C_a(x),Z_0(y)\}=0$. 
The Poisson bracket $\{Z_a(x),Z_0(y)\}=0$ was already computed in (\ref{4.11}) which we can 
use here because it is independent of $A$ and we showed in (\ref{4.16}), (\ref{4.17}), (\ref{4.18}) 
that $Z_a$ takes the form (\ref{4.24}). Thus also the seven constraints found so far are in involution.

We now investigate the stability of $Z_0$. Since $Z_0$ depends only on $h_{ab},f$ the contribution 
from the potential $V$ in $H$ drops out. Thus 
\ba \label{4.27}
&& \{\int d^3x H(x), Z_0(y)\}
=-\int d^3x \{[p^{ab}_T p_{ab}^T+\frac{1}{2}(\vec{p}+u\vec{p}_0)^T M^{-1} (\vec{p}+u\vec{p}_0)](x),[\vec{r}_\perp^T \Delta\vec{q}+6 s^c_{T,c}](y)\}
\nonumber\\
&=&-12 \partial_{y^c}\partial_{y^d} \int d^3x p_{ab}^T(x) \{p^{ab}_T(x),h_{cd}^T(y)\}
-\Delta_y \int d^3x [(\vec{p}+u \vec{p_0})^T M^{-1}\vec{r}_\perp](x)
\nonumber\\
&=&-12 p^{ab}_{T,ab}
-\Delta [(\vec{p}+u \vec{p_0})^T M^{-1}\vec{r}_\perp]
\nonumber\\
&=&-12 p^{ab}_{T,ab}
-\frac{4\kappa}{d}(K-S)\Delta [(1,1)\cdot (\vec{p}+u \vec{p_0})]
\nonumber\\
&=&-12 p^{ab}_{T,ab}
+\frac{16\kappa}{d}\Delta(p_f+p_s-u)
\nonumber\\
&=&-12 [p^{ab}_{T,ab}+\Delta(p_f+p_s-u)]
=-12 [p^{ab}_{,ab}+\Delta p_f -Delta u]=- 6\partial_a [2p^{ab}_{,b}+2p_{f,a} -(u_{,a}+\Delta u_a)]
\nonumber\\
&=& -6 Z^a_{,a}
\ea
and $Z_0$ is already stabilised.

In conclusion, we obtain only seven first class constraints consisting of three primary, three secondary and 
one tertiary constraint. The theory has three propagating degrees of freedom.

\section{Reduced phase space}
\label{s5}

The reduced phase space description consists of a canonical transformation from the set of ten canonical pairs 
$(f,p_f),(u_a, p^a),(h_{ab},p^{ab})$ to an adapted canonical chart which consists of seven or eight 
canonical pairs whose momentum coordinates are given by the seven or eight first class constraints.
Being a canonical chart, this means that the configuration coordinates conjugate to the constraints are 
pure gauge and that the remaining three or two canonical pairs are gauge invariant observables.
This has to be done for $\kappa=0$ and 
generic $C$ respectively $\kappa\not=0$ and generic $A,C$ separately.
For convenience we list the eight constraints
\be \label{5.1}
C_a=p_a+s_a+\frac{C}{4}(s-f)_{,a},\; C_0=\vec{r}^T\vec{p}-2(C+1)u, \; Z_a=2 p_{ab,b}+2 p_{f,a}-(u_{,a}+\Delta u_a),\,
Z_0=-(\Delta \vec{r}_\perp^T\vec{q}+6 s^a_{T,a})
\ee
relevant for the $\kappa=0$ case. For the $\kappa\not=0$ case we just need to drop $C_0$. 
These constraints are first class and generate gauge transformations. We can use $C_a$ to gauge 
$u_a$. As $Z_a$ depends only on the longitudinal part of $p_{ab}$ we can use $Z_a$ to gauge 
the longitudinal part of $h_{ab}$. This motivates the split 
\be \label{5.2}
h_{ab}=h_{ab}^\perp+2 w_{(a,b)},\;p^{ab}=p^{ab}_\perp+2 v^{(a,b)},\; h^{ab}_{\perp,b}=p^{ab}_{\perp,b}=0
\ee
With the transversal projector $\pi^a_b=\delta^a_b-\Delta^{-1}\partial^a\partial_b$ we have explicitly 
\be \label{5.3}
\{p^{ab}_\perp(x),h_{cd}^\perp(y)\}=\pi^a_{(c}(x) \pi^b_{d)}(x)\delta(x,y)
\ee
It follows 
\be \label{5.4}
s=\delta^{ab} h_{ab}=s_\perp+2w^a_{,a},\; p_s=\frac{1}{3}\delta_{ab} p^{ab}=\frac{1}{3}(p_\perp+2v^a_{,a}),\;
s_\perp:=\delta^{ab} h_{ab}^\perp,\; p_\perp:=\delta_{ab} p^{ab}_\perp
\ee
and 
\be \label{5.4a}
s^a_{T,a}=(h^{ab}-\frac{1}{3}s\delta^{ab})_{,ab}=\Delta (2 w^a_{,a}-\frac{1}{3}(s_\perp+2w^a_{,a})=\frac{1}{3}(4 w^a_{,a}-s_\perp)
\ee

We rewrite the constraints in these variables 
\ba \label{5.5}
C_a &=& p_a+\Delta w_a+w^b_{,ba}+\frac{C}{4}(s_\perp+2w^b_{,b}-f)_{,a}
\nonumber\\
C_0 &=& K p_f+\frac{S}{3}(p_\perp+2v^a_{,a})-2(C+1)u
\nonumber\\
Z_a &=& 2(\Delta v_a+ v^b_{,ba})+2p_{f,a}-(\Delta u_a+u_{,a})
\nonumber\\
-Z_0 &=&  -S\Delta f+K \Delta(s_\perp+2w^a_{,a})+2(4 w^a_{,a}-s_\perp)  
=\Delta(-S f+(K+4) 2w^a_{,a}+(K-2) s_\perp)
\nonumber\\
&=& 3\Delta [(C+2)(2 w^a_{,a}-f)+C s_\perp]=:3 \Delta \hat{Z}_0
\ea

\subsection{Case $\kappa\not=0$}
\label{s5.1}

The easiest way to derive the canonical pair of invariants is to perform canonical 
transformations which display the variables conjugate to the constraints and the rest.
We start here with the $\kappa\not=0$ case which needs one step of reduction less 
than in the $\kappa=0$ case. The $\kappa=0$ case reduction can then be performed  
by following up on the $\kappa\not=0$ case. The first fact to notice that none of the 
constraints depends on the transverse trace free components 
\be \label{5.6}
h_{ab}^{\perp T}=
h^\perp_{ab}-\frac{1}{2}\pi_{ab} \pi^{cd} h^\perp_{cd}=h^\perp_{ab}-\frac{1}{2}\pi_{ab} s_\perp,\;
p^{ab}_{\perp T}=
p_\perp^{ab}-\frac{1}{2}\pi^{ab} \pi_{cd} p_\perp^{cd}=p_\perp^{ab}-\frac{1}{2}\pi_{ab} p_\perp,\;
\ee
These variables are therefore automatically gauge invariant as they have vanishing Poisson brackets 
with all variables that appear in the constraints. This follows from the following 
calculation where we perform integrations by parts without explicitly mentioning and where we 
drop total functional differentials without explicitly mentioning. The symplectic 
potential can in this sense be rewritten as follows, noting that under the integral the transverse and tracefree
decomposition projects onto the conjugate variable and noting that $\pi_{ab} p^{ab}=\pi_{ab} p^{ab}_\perp=p_\perp$.
We must distinguish between the cases $C=-2$ and $C\not=-2$.

\subsubsection{Case $C\not=-2$}
\label{s5.1.1}

\ba \label{5.7}  
\Theta &=& \int d^3x (p_f [\delta f]+p^a [\delta u_a]+p^{ab} [\delta h_{ab}])
\nonumber\\
&=& \int d^3x (p_f [\delta f]+p^a [\delta u_a]+p^{ab}_\perp [\delta h_{ab}^\perp])+2p^{ab} [\delta w_{(a,b)}])
\nonumber\\
&=& \int d^3x (p_f [\delta f]+p^a [\delta u_a]+p^{ab}_\perp ([\delta h_{ab}^{\perp T}]+\frac{1}{2}\pi_{ab} [\delta s_\perp])-2 p^{ab}_{,b} [\delta w_a])
\nonumber\\
&=& \int d^3x (p_f [\delta f]+p^a [\delta u_a]+p^{ab}_{\perp T} [\delta h_{ab}^{\perp T}]+\frac{1}{2} p_\perp [\delta s_\perp]-2 p^{ab}_{,b} [\delta w_a])
\nonumber\\
&=& \int d^3x (p^{ab}_{\perp T} [\delta h_{ab}^{\perp T}]+p_f [\delta f]+p^a [\delta u_a]+\frac{1}{2} p_\perp [\delta s_\perp]
-(Z_a +\Delta u_a + u_{,a}-2 p_{f,a}) [\delta w_a])
\nonumber\\
&=& \int d^3x (p^{ab}_{\perp T} [\delta h_{ab}^{\perp T}] - Z^a [\delta w_a] -[\delta p_f] f+p^a [\delta u_a]+\frac{1}{2} p_\perp [\delta s_\perp]
+(\Delta [\delta u_a] + [\delta u]_{,a}-2 [\delta p_{f,a}]) w_a)
\nonumber\\
&=& \int d^3x (p^{ab}_{\perp T} [\delta h_{ab}^{\perp T}] - Z^a [\delta w_a] +[\delta p_f] (2w^a_{,a}-f)+(p^a+\Delta w_a+w^b_{,ba}) [\delta u_a]+
\frac{1}{2} p_\perp [\delta s_\perp])
\nonumber\\
&=& \int d^3x (p^{ab}_{\perp T} [\delta h_{ab}^{\perp T}] - Z^a [\delta w_a] +[\delta p_f] (2w^a_{,a}-f)+(C_a -\frac{C}{4}(s_\perp + 2w^b_{,b})-f)_{,a}) [\delta u_a]
+\frac{1}{2} p_\perp [\delta s_\perp])
\nonumber\\
&=& \int d^3x (p^{ab}_{\perp T} [\delta h_{ab}^{\perp T}] - Z^a [\delta w_a] + C^a [\delta u_a]
\nonumber\\
&&
+[\delta p_f] (2w^a_{,a}-f)+\frac{C}{4}([\delta (s_\perp+ 2w^b_{,b})-f)]) (Z_L-2v^a_{,a}-p_f)
+\frac{1}{2} p_\perp [\delta s_\perp])
\nonumber\\
&=& \int d^3x (p^{ab}_{\perp T} [\delta h_{ab}^{\perp T}] - Z^a [\delta w_a] + C^a [\delta u_a]+\frac{C}{4} Z_L [\delta(s_\perp +2w^a_{,a}-f)]
\nonumber\\
&&
+[\delta p_f] (2w^a_{,a}-f)-\frac{C}{4} [\delta (2w^b_{,b})-f)]) (2v^a_{,a}+p_f)
+(\frac{1}{2} p_\perp-\frac{C}{4}(2 v^a_{,a}+p_f)) [\delta s_\perp])
\nonumber\\
&=& \int d^3x (p^{ab}_{\perp T} [\delta h_{ab}^{\perp T}] - Z^a [\delta w_a] + C^a [\delta u_a]+\frac{C}{4} Z_L [\delta(s_\perp +2w^a_{,a}-f)]
-(p_f+\frac{C}{4}(2v^b_{,b}+p_f)) [\delta (2w^a_{,a})-f)]) 
\nonumber\\
&&
+(\frac{1}{2} p_\perp-\frac{C}{4}(2 v^a_{,a}+p_f)) [\delta s_\perp])
\nonumber\\
&=& \int d^3x (p^{ab}_{\perp T} [\delta h_{ab}^{\perp T}] - Z^a [\delta w_a] + C^a [\delta u_a]+\frac{C}{4} Z_L [\delta(s_\perp +2w^a_{,a}-f)]
-(p_f+\frac{C}{4}(2v^b_{,b}+p_f)) \frac{1}{C+2}[\delta(\hat{Z}_0-C s_\perp]) 
\nonumber\\
&&
+(\frac{1}{2} p_\perp-\frac{C}{4}(2 v^a_{,a}+p_f)) [\delta s_\perp])
\nonumber\\
&=& \int d^3x (p^{ab}_{\perp T} [\delta h_{ab}^{\perp T}] - Z^a [\delta w_a] + C^a [\delta u_a]+\frac{C}{4} Z_L [\delta(s_\perp +2w^a_{,a}-f)]
+\frac{1}{C+2}\hat{Z}_0 \delta[p_f+\frac{C}{4}(2v^b_{,b}+p_f)] 
\nonumber\\
&&
+(\frac{1}{2} p_\perp-\frac{C}{4}(2 v^a_{,a}+p_f)+\frac{C}{C+2}(p_f+\frac{C}{4}(2v^b_{,b}+p_f)) ) [\delta s_\perp])
\nonumber\\
&=& \int d^3x (p^{ab}_{\perp T} [\delta h_{ab}^{\perp T}] - Z^a [\delta w_a] + C^a [\delta u_a]+\frac{C}{4} Z_L [\delta(s_\perp +2w^a_{,a}-f)]
+\frac{1}{C+2}\hat{Z}_0 \delta[p_f+\frac{C}{4}(2v^b_{,b}+p_f)] 
\nonumber\\
&&
+\frac{1}{2(C+2)}((C+2) p_\perp+C(p_f-2v^b_{,b})) [\delta s_\perp])
\ea
where we defined 
\be \label{5.8}
Z_L:=\frac{1}{2}\Delta^{-1} Z^a_{,a}=(2v^a_{,a}+p_f-u^a_{,a})
\ee
The above calculation reveals the conjugate pairs 
\ba\label{5.9}
&& (h_{ab}^{\perp T},p^{ab}_{\perp T}),\; (\hat{s}_\perp:=\frac{1}{2(C+2)}s_\perp,\hat{p}_\perp:=(C+2)p_\perp+C(p_f-2v^a_{,a})),\;
\\
&&(u_a, C^a),\; (\hat{w}_a:=-(w_a+\frac{C}{8} \Delta^{-1}(s_\perp +2w^b_{,b}-f))_{,a}), Z^a),\; 
(\hat{p}_f:=\frac{1}{C+2}(1+\frac{C}{4})p_f+\frac{C}{2} v^a_{,a}),\hat{Z}_0)
\nonumber
\ea
The constraints $C_a,Z_a,Z_0$ are respectively naturally solved for $p^a, v^a, f$ when $C\not=-2$ 
while $u_a, w_a, p_f$ can be gauged. Thus the last seven conjugate pairs in the list (\ref{5.9}) are pure 
gauge degrees of freedom while the first three conjugate pairs are observable invariants.
Indeed, $p_\perp$ does not enter any of $C_a, Z_a, Z_0$ and thus $s_\perp$ trivially has vanishing 
Poisson brackets with all constraints. On the other hand $\hat{p}_\perp$ only depends on the momenta
$p_{ab},p_f$ and no configuration coordinates, thus has vanishing Poisson brackets with 
$Z_a$. To confirm the invariance with respect to the other constraints we note 
$\delta^{ab} p_{ab}=p_\perp+2w^a_{,a},\, 2w^a_{,a}=\Delta^{-1}p^{ab}_{,ab}$ so that 
\be \label{5.10}     
\hat{p}_\perp=(C+2)p^a_a+Cp_f-2(C+1)\Delta^{-1} p^{ab}_{,ab}
\ee
Therefore using $Z_0=-3(-(C+2)\Delta f+C\Delta s+2s^a_{,a})$
\ba \label{5.11}
&& \{\hat{p}_\perp(x),C_a(T^a)\}
=[(C+2)\delta_{ab}-2(C+1) \frac{\partial_a\partial_b}{\Delta}(x)] \int d^3y (-T^{c_,d}-\frac{C}{4}\delta^{cd}T^e_{,e})(y)\{p^{ab}(x),h_{cd}(y)\}
\nonumber\\
&&
+\frac{C^2}{4}\int d^3y T^a_{,a}(y) \{p_f(x),f(y)\}
\nonumber\\
&=& -[(C+2)\delta_{ab}-2(C+1) \frac{\partial_a\partial_b}{\Delta}](T^{(a,b)}+\frac{C}{4}\delta^{ab} T^c_{,c})+\frac{C}{4} T^a_{,a}
\nonumber\\
&=& (-[(C+2)(1+\frac{3C}{4})-2(C+1)(1+\frac{C}{4})] +\frac{C^2}{4}) T^a_{,a} =0
\nonumber\\
&& \{\hat{p}_\perp(x),-\frac{1}{3} Z_0(T^0)\}
=[(C+2)\delta_{ab}-2(C+1) \frac{\partial_a\partial_b}{\Delta}(x)] \int d^3y (C \Delta T^0\delta^{cd}+2T^{0,cd})(y) \{p^{ab}(x),h_{cd}(y)\}
\nonumber\\
&&
-C(C+2)\int d^3y (\Delta T^0)(y) \{pf_(x),f(y)\}
\nonumber\\
&=& 
[(C+2)\delta_{ab}-2(C+1) \frac{\partial_a\partial_b}{\Delta}] (C \Delta T^0\delta^{ab}+2T^{0,ab}) 
-C(C+2) ()\Delta T^0)(y) 
\nonumber\\
&=& 
[(C+2)\delta_{ab}-2(C+1) \frac{\partial_a\partial_b}{\Delta}] (C \Delta T^0\delta^{ab}+2T^{0,ab}) 
-C(C+2) (\Delta T^0)
\nonumber\\
&=&
[(C+2)(3C+2)-2(C+1)(C+2)-C(C+2)](\Delta T^0)=0
\ea

\subsubsection{Case $C=-2$}
\label{s5.1.2}

In the case $C=-2$ the constraints simplify to 
\ba \label{5.12}
C_a &=& p_a+\Delta w_a+w^b_{,ba}-\frac{1}{2}(s_\perp+2w^b_{,b}-f)_{,a}
\nonumber\\
C_0 &=& 2(-2 p_f+u)
\nonumber\\
Z_a &=& 2(\Delta v_a+ v^b_{,ba})+2p_{f,a}-(\Delta u_a+u_{,a})
\nonumber\\
-Z_0 &=&  
-6\Delta s_\perp=:-6 \Delta \hat{Z}_0
\ea
An equivalent set is therefore
\be \label{5.13}
\hat{C}_a=p_a+\Delta w_a+\frac{1}{2}f_{,a},\; \hat{C}_0=u-2p_f,\;Z_a,\; Z_\perp=s_\perp
\ee
The calculation (\ref{5.7}) now must be repeated because we can no longer divide 
by $C+2$  
\ba \label{5.14}
\Theta &=& \int d^3x (p^{ab}_{\perp T}[\delta h_{ab}^{\perp T}]+\frac{1}{2} p_\perp [\delta s_\perp]+p^a [\delta u_a] +p_f [\delta f] -2p^{ab}_{,b} [\delta w_a])
\nonumber\\
&=& \int d^3x (p^{ab}_{\perp T}[\delta h_{ab}^{\perp T}]-\frac{1}{2} Z_\perp [\delta p_\perp]+p^a [\delta u_a] +p_f [\delta f] 
-(Z_a - 2p_{f,a} +\Delta u_a +u_{,a})[\delta w_a])
\nonumber\\ 
&=& \int d^3x (p^{ab}_{\perp T}[\delta h_{ab}^{\perp T}]-\frac{1}{2} Z_\perp [\delta p_\perp] - Z^a \delta w_a+(p^a+\Delta w_a+w^b_{,ba}) [\delta u_a] 
+p_f [\delta (f-2 w^a_{,a})])
\nonumber\\ 
&=& \int d^3x (p^{ab}_{\perp T}[\delta h_{ab}^{\perp T}]-\frac{1}{2} Z_\perp [\delta p_\perp] - Z^a \delta w_a+(\hat{C}_a+w^b_{,ba}-\frac{1}{2}f_{,a}) [\delta u_a] 
+p_f [\delta (f-2 w^a_{,a})])
\nonumber\\ 
&=& \int d^3x (p^{ab}_{\perp T}[\delta h_{ab}^{\perp T}]-\frac{1}{2} Z_\perp [\delta p_\perp] - Z^a \delta w_a+
+\hat{C}^a [\delta u_a]+(p_f-\frac{1}{2}u) [\delta (f-2 w^a_{,a})])
\ea
This demonstrates that we have the canonical pairs 
\be \label{5.15}
(h_{ab}^{\perp T},p^{ab}_{\perp T}),\; (\hat{f}=f-2w^a_{,a}, \hat{p}_f=p_f-\frac{u}{2}), (-\frac{1}{2} p_\perp,Z_\perp),\; 
(u_a, \hat{C}^a),\; (w_a,Z^a)
\ee
The constraints $\hat{C}_a, Z_a, Z_\perp$ are naturally solved for $p^a,v^a,s_\perp$ respectively and thus 
$u_a,w_a,p_\perp$ are pure gauge. For $C=-2$ the three gauge invariant pairs include next to the transverse trace free 
modes the variables $\hat{f}, \hat{p}_f$. Clearly the Poisson brackets 
$\{\hat{C}_a,\hat{f}\},\{Z_\perp,\hat{f}\},\{Z_a,\hat{p}_f\},\{Z_\perp,\hat{p}_f\}$ vanish as $\hat{f}$ does not involve 
$u_a$ and $\hat{p}_f$ does not involve $f,w_a,p_a$. We have using $2w^a_{,a}=\Delta^{-1} \partial^a\partial^b h_{ab}$
\ba \label{5.16}
&& \{Z_a(T^a),\hat{f}(y)\}=\int d^3x T^a(x)\; \{[2 p^{ba}_{,b}+2p_{f,a}](x), [f-\Delta^{-1} h^{cd}_{,cd}](y)\}
\nonumber\\
&=& 2 \Delta^{-1} \partial_c \partial_d T^{(c,d)}-2T^a_{,a} =0
\nonumber\\
&&\{\hat{C}_a(T^a),\hat{p}_f(y)\}=\int d^3x T^a(x)\;\{[p_a+\frac{1}{2} f_{,a}](x),[p_f-\frac{1}{2} u](y)\} 
\nonumber\\
&=& -\frac{1}{2} \partial_b T^a \delta_{ab}+\frac{1}{2} T^a_{,a}=0
\ea
indeed. We note that at $C=-2$
\be \label{5.17} 
\hat{p}_\perp:=(C+2)p_\perp+C(p_f-2v^a_{,a})=-2(p_f-2v^a_{,a})=-2(p_f-(Z_L-p_f+u))=-4(\hat{p}_f-Z_L/2)
\ee
so that the gauge invariant momenta $\hat{p}_\perp$ for $C\not=-2$ and $\hat{p}_f$ for $C=-2$ are equal 
on the constraint surface modulo a numerical factor. However the gauge invariant configuration variables 
$s_\perp$ and $\hat{f}$ involve mutually distinct configuration variables and are not at all related.

\subsection{Case $\kappa=0$}
\label{s5.2}

So far the 8th constraint $C_0$ was ignored. Invoking it leads to further symplectic reduction. Again we need to 
treat the value $C=-2$ separately.

\subsubsection{Case $C\not=-2$} 
\label{s5.2.1}

We can pick up the calculation from (\ref{5.7}) and must invoke in addition 
\ba \label{5.18}
C_0 &=& K p_f+\frac{S}{3}(p_\perp+2v^a_{,a})-2(C+1)u
=(3C+2) p_f+(C+2)(p_\perp+2v^a_{,a})-2(C+1)(2 v^a_{,a}+p_f-Z_L)
\nonumber\\
&=& (C+2)p_\perp+C(p_f-2 v^a_{,a})+2(C+1) Z_L=p_\perp-2(C+1)Z_L
\ea
It follows that in (\ref{5.7}) becomes 
\ba \label{5.19}
\Theta &=& \int d^3x (p^{ab}_{\perp T} [\delta h_{ab}^{\perp T}] - Z^a [\delta w_a] + C^a [\delta u_a]
+Z_L [\delta (\frac{C}{4}(s_\perp +2w^a_{,a}-f) - \frac{C+1}{C+2} s_\perp)]
\nonumber\\
&&
+\frac{1}{C+2}\hat{Z}_0 \delta[p_f+\frac{C}{4}(2v^b_{,b}+p_f)] 
+\frac{1}{2(C+2)} C_0[\delta s_\perp])
\ea
This reveals the conjugate pairs 
\ba \label{5.20}
&& (h_{ab}^{\perp T},p^{ab}_{\perp T}),\; (s_0:=\frac{1}{2(C+2)}s_\perp,C_0),\;
(u_a, C^a),\; (w_a+\Delta^{-1}(\frac{C}{8} (s_\perp +2w^b_{,b}-f)-\frac{C+1}{2(C+1)s_\perp})_{,a}, -Z^a),\; 
\nonumber\\
&&
(1+\frac{C}{4})p_f+\frac{C}{2} v^a_{,a},\frac{1}{C+2}\hat{Z}_0)
\ea
and the only gauge invariant degrees of freedom are the transverse trace free modes.

\subsubsection{Case $C=-2$} 
\label{s5.2.2}

We can pick up the calculation from (\ref{5.14}) and must invoke in addition 
\be \label{5.21}
\hat{C}_0=u-2p_f=-2 \hat{p}_f
\ee
Thus (\ref{5.14}) becomes 
\be \label{5.22}
\Theta
= \int d^3x (p^{ab}_{\perp T}[\delta h_{ab}^{\perp T}]-\frac{1}{2} Z_\perp [\delta p_\perp] - Z^a \delta w_a+
+\hat{C}^a [\delta u_a]-C_0 \frac{1}{2}[\delta (f-2 w^a_{,a})])
\ee
This demonstrates that we have the canonical pairs 
\be \label{5.23}
(h_{ab}^{\perp T},p^{ab}_{\perp T}),\; (f_0=-1/2 \hat{f},C_0) (-\frac{1}{2} p_\perp,Z_\perp),\; 
(u_a, \hat{C}^a),\; (w_a,Z^a)
\ee
and again the only gauge invariant degrees of freedom are the transverse trace free modes.

\section{Reduced Hamiltonian}
\label{s6}

By construction, the Hamiltonian $\int d^3x H(x)$ is weakly gauge invariant, i.e. it has 
vanishing Poisson brackets with all constraints when the constraints hold. Since the constraints 
are in involution and are linear monomials in all variables, this means that the Hamiltonian, 
which is a quadratic monomial in all variables, is a linear combination 
of a strongly gauge invariant quadratic monomial of only gauge invariant canonical pairs 
or terms linear or quadratic in the constraints. The coefficients of the linear constraint contributions 
are not necessarily gauge invariant and also depend on the variables conjugate to the constraints 
while the coefficients of the quadratic contributions are numerical. 
The reduced Hamiltonian $\hat{H}$ is the effective Hamiltonian which generates the 
same dynamics on gauge invariant functions as the Hamiltonian $H$ when the constraints hold. 
It therefore coincides with the strongly gauge invariant quadratic monomial which 
can be written in the gauge invariant canonical coordinates that
have been derived in the previous section via symplectic reduction. 
In this section we derive those explicit expressions. Again we have to distinguish the cases 
$\kappa=0$ and $\kappa\not=0$. A term in the Hamiltonian common in both cases is, remembering
$\delta_{ab} p^{ab}=3 p_s$
\ba \label{6.1}
&& \int d^3xp^{ab}_T p_{ab}^T
= \int d^3x (p^{ab}-p_s\delta^{ab})(p_{ab}-p_s\delta_{ab})
=\int (p^{ab}p_{ab}-3 p_s^2)
\nonumber\\
&=& \int d^3x (p^{ab}_\perp p_{ab}^\perp+4 v^{(a,b)} v_{(a,b)}-\frac{1}{3} (p_\perp+2v^a_{,a})^2)
=\int ((p^{ab}_{\perp T}+\frac{1}{2}\pi^{ab} p_\perp) (p_{ab}^{\perp T}+\frac{1}{2} \pi_{ab} p_\perp)
\nonumber\\
&&
-2 v^a \Delta v_a +2 (v^a_{,a})^2-\frac{1}{3} (p_\perp+2v^a_{,a})^2)
\nonumber\\
&=&\int d^3x (p^{ab}_{\perp T} p_{ab}^{\perp T}+\frac{1}{2} p_\perp^2-2 v^a \Delta v_a +2 (v^a_{,a})^2-\frac{1}{3} (p_\perp+2v^a_{,a})^2)
\ea
where $\pi_{ab} p^{ab}_{\perp T}=0, \pi_{ab}\pi^{ab}=2$ was used. 

We also will need the following identities: Let $g_a:=2v_a-u_a,\; \tilde{g}_a:=2v_a+u_a,\; g:=g^a_{,a}, \; \tilde{g}:=\tilde{g}^a_{,a}$.
In terms of these 
\be \label{6.2}
Z_a=\Delta g_a+g_{,a}+2p_{f,a}, \; Z_L=g+p_f=(2\Delta)^{-1} Z^a_{,a}
\ee
Then 
\ba \label{6.3}
K' &:=& \int d^3x -2(v^a[\Delta v_a]+(v^a_{,a})^2)+\frac{1}{2}(u^a[\Delta u_a]+u^2)
=-\frac{1}{2} \int d^3x (\tilde{g}^a [\Delta g_a] )+\tilde{g}g)
\nonumber\\
&=&
-\frac{1}{2} \int d^3x (\tilde{g}^a [Z_a-g_{,a}-2p_{f,a}] )+\tilde{g}g)
=-\frac{1}{2} \int d^3x (\tilde{g}^a Z_a +2 \tilde{g}(p_f+g))
\nonumber\\
&=&-\frac{1}{2} \int d^3x (\tilde{g}^a Z_a +2 \tilde{g} Z_L)
\ea
is a linear combination of constraints which appears in the Hamiltonian due to the $u_a$ dependent contribution 
\be \label{6.4}
V_u=\frac{1}{2}\int d^3x(u^2-u_{a,b}u^{a,b})=\frac{1}{2}\int d^3x(u^2+u^a [\Delta u_a])
\ee
in the potential term. We also define
\be \label{6.5}
K_{\perp T}:=\int d^3x p^{ab}_{\perp T} p_{ab}^{\perp T},\; 
V_{\perp T}:=\frac{1}{4}\int d^3x  h^{ab}_{\perp T} (-\Delta) h_{ab}^{\perp T},\;
\hat{K}:=K-K_{\perp T}+V_u-K'
\ee
The potential term without the $u_a$ contribution reads with $k:=2w^a_{,a}-f,\; \hat{Z}_0=C s_\perp+(C+2)k,
s-f=s_\perp+k$
\ba \label{6.5a}
4(V-V_u)
&=&\int d^3x (h^{ab,c} h_{ab,c}+f^{,a} f_{,a}+ A(s-f)^{,a} (s-f)_{,a}-2 s^a s_a-Cs^a(s-f)_{,a})
\\
&=&\int d^3x (-h^{ab}_\perp (\Delta h_{ab}^\perp)-2 w^{a,b}(\Delta(w_{a,b}+w_{b,a}))-f(\Delta f)-A (s-f) (\Delta (s-f))
\nonumber\\
&&
-2 (\Delta w^a+w^{b,a}_{,b})(\Delta w_a+w^c_{,ca})+2 C (s-f)(\Delta w^a_{,a}))
\nonumber\\
&=&\int d^3x (-h^{ab}_\perp (\Delta h_{ab}^\perp)+2 w^a(\Delta^2 w_a)-2w^a_{,a})(\Delta w^b_{,b})-f(\Delta f)-A (s-f) (\Delta (s-f))
\nonumber\\
&&
-2w^a (\Delta^2 w_a)+4w^a_{,a})(\Delta w^b_{,a})+2w^a_{,a}\Delta w^b_{,b}+2 C (s-f)(\Delta w^a_{,a}))
\nonumber\\
&=&\int d^3x (-h^{ab}_\perp (\Delta h_{ab}^\perp)-f(\Delta f)+4 w^a_{,a} (\Delta w^b_{,b})-A (s-f) (\Delta (s-f))
+C (s-f)(\Delta (k+f)
\nonumber\\
&=&\int d^3x (-h^{ab}_\perp (\Delta h_{ab}^\perp)+(2w^a_{,a}+f)(\Delta (2w^b_{,b})-f)-A (s-f) (\Delta (s-f))
+C (s-f)(\Delta (k+f))
\nonumber\\
&=&\int d^3x (-h^{ab}_\perp (\Delta h_{ab}^\perp)+k(\Delta k)+(2k+C(s-f))(\Delta f)-A (s-f) (\Delta (s-f))
+C (s-f)(\Delta k)
\nonumber\\
&=&\int d^3x (-h^{ab}_\perp (\Delta h_{ab}^\perp)+k(\Delta k)+(C s_\perp+(C+2)k)(\Delta f)-A (s-f) (\Delta (s-f))
+C (s-f)(\Delta k)
\nonumber\\
&=&\int d^3x (-h^{ab}_\perp (\Delta h_{ab}^\perp)+k(\Delta k)+\hat{Z}_0(\Delta f)-A (s-f) (\Delta (s-f))
+C (s-f)(\Delta k)
\nonumber\\
&=&\int d^3x (-h^{ab}_{\perp T} (\Delta h_{ab}^{\perp T})-\frac{1}{2} s_\perp (\Delta s_\perp)+k(\Delta k)+\hat{Z}_0(\Delta f)-A (s-f) (\Delta (s-f))
+C (s-f)(\Delta k))
\nonumber
\ea
Note that for $\kappa\not=0$ the quantity $s_\perp$ is a gauge gauge invariant observable and $Z_0$ is in involution, therefore also $k$ 
is gauge invariant. Thus (\ref{6.5a}) is written in terms gauge invariant functions and a term linear in $\hat{Z}_0$ for $\kappa\not=0$. 

\subsection{Case $\kappa=0$}
\label{s6.1}

We have 
\be \label{6.6}
\hat{K}
=\int d^3x(\frac{1}{2} p_\perp^2+4 (v^a_{,a})^2-\frac{1}{3} (p_\perp+2v^a_{,a})^2)-\frac{24}{N^2}(\vec{r}_\perp^T(\vec{p}+u\vec{p}_0))^2)
\ee
We again need to treat the cases $C=-2$ and $C\not=-2$ separately.

\subsubsection{Case $C\not=-2$}
\label{s6.1.1}

We solve the constraints $C_0,Z_L$ with $v:=v^a_{,a},\;C'_0:=C_0-2(C+1)Z_L$ for 
\ba \label{6.7}
&& u= 2v+p_f-Z_L, \; p_s=\frac{1}{3}(p_\perp+2v)=\frac{1}{S}(C_0+2(C+1)u-Kp_f)=\frac{1}{S}(C_0+2(C+1)(2v+p_f-Z_L)-Kp_f)
\nonumber\\
&& = \frac{1}{S}(C'_0+2C+1)(2v)-C p_f),\;
p_\perp=\frac{1}{C+2}(C'_0+2C+1)(2v)-C p_f)-2v=\frac{3}{S}(C'_0+C(2v-p_f))
\ea
Then 
\ba \label{6.8}
&& S(\vec{r}_\perp^T(\vec{p}+u\vec{p}_0))
=S(-S(p_f-(1+\frac{C}{4}u)))+Kp_s+\frac{C}{4}u))
\\
&=&S(-S p_f+Kp_s+(S(1+\frac{C}{4})+K\frac{C}{4})u)
=S(-S p_f+Kp_s+(S(1+\frac{C}{4})+K\frac{C}{4})(2v+p_f-Z_L))
\nonumber\\
&=& S(\frac{C}{4} (K+S) p_f+Kp_s+(S(1+\frac{C}{4})+K\frac{C}{4})(2v-Z_L))
\nonumber\\
&&
=\frac{CS}{4} (K+S) p_f+K (C_0'+2(C+1)(2v)-C p_f)+S(S(1+\frac{C}{4})+K\frac{C}{4})(2v-Z_L))
\nonumber\\
&=&\frac{CS}{4} (K+S) p_f+K (2(C+1)(2v)-C p_f)+S(S(1+\frac{C}{4})+K\frac{C}{4})(2v) +[KC_0'-S(S(1+\frac{C}{4})+K\frac{C}{4})Z_L]
\nonumber\\
&=& \frac{C}{4} (S^2+K(S-4)) p_f+(K 2(C+1)+S(S(1+\frac{C}{4})+K\frac{C}{4}) (2v))+N\hat{C}_0'
\nonumber\\
&=&\frac{C}{4} (S^2+K^2) p_f+(K [2(C+1)+\frac{SC}{4}]+S^2(1+\frac{C}{4})) (2v))+N\hat{C}_0'
=(K^2+S^2)(\frac{C}{4} p_f+(1+\frac{C}{4}) (2v))+N\hat{C}_0'
\nonumber
\ea
where
$\hat{C}_0':=\frac{1}{N}(KC_0'-S(S(1+\frac{C}{4})+K\frac{C}{4})Z_L)$
and we used 
\be \label{6.9}
S-4=K, \; K(1+\frac{C}{4})=(S-4)(1+\frac{C}{4})=\frac{SC}{4}+S-C-4=\frac{SC}{4}+2(C+1)
\ee
Accordingly 
\ba \label{6.10}
\hat{K} &=& \frac{1}{S^2}\int d^3x [\frac{9}{2}(C_0'+C(2v-p_f))^2+S^2 (2v)^2-3(2(C+1)(2v)-Cp_f)^2-24(\hat{C}_0'+\frac{C}{4} p_f+(1+\frac{C}{4}) (2v))^2]
\nonumber\\
&=& \frac{1}{S^2}\int d^3x 
[p_f^2(\frac{9}{2}-3-\frac{24}{16})C^2+(2v)^2(\frac{9}{2}C^2+S^2-12(C+1)^2-24(1+\frac{C}{4})^2)
\nonumber\\
&&
+(2v)p_f(-9C^2+12 C(C+1)-48\frac{C}{4}(1+\frac{C}{4})]+O(C)
\nonumber\\
&=& \frac{1}{S^2}\int d^3x 
[\frac{3}{2}(2v)^2(3C^2+6(C+2)^2-8(C+1)^2-16(1+\frac{C}{4})^2)
\nonumber\\
&&
+(2v)p_f(-9C^2+12 C(C+1)-3C(C+4)]+O(C)
\nonumber\\
&=& \frac{1}{S^2}\int d^3x 
[\frac{3}{2}(2v)^2[3C^2+6(C+2)^2-8(C+1)^2-(4+C)^2]+O(C)
\nonumber\\
&=& \frac{1}{S^2}\int d^3x 
[\frac{3}{2}(2v)^2[
C^2(3+6-8-1)+C(24-16-8)+(24-8-16)]+O(C)
\nonumber\\
&=& O(C)
\ea
where $O(C)$ denotes the terms linear and quadratic in $C_0',\hat{C}_0'$ that are obtained by 
carrying out the squares and which we did not display explicitly here.

For the potential term we write $k=\frac{1}{C+2}(\hat{Z_0}-C s_\perp)$ and obtain with 
\be \label{6.11a}
(C+2)(s-f)=(C+2)(s_\perp+k)=\hat{Z}_0+2s_\perp
\ee
that
\ba \label{6.11}
&& 4(V-V_u-V_{\perp T})=\frac{1}{(C+2)^2}
\int d^3x (-\frac{1}{2} (C+2)^2 s_\perp (\Delta s_\perp)+(\hat{Z}_0-C s_\perp)(\Delta (\hat{Z}_0-s_\perp))+(C+2)^2\hat{Z}_0(\Delta f)
\nonumber\\
&&
-A (2 s_\perp+\hat{Z}_0) (\Delta (2s_\perp+\hat{Z}_0))
+C (2 s_\perp+\hat{Z}_0)(\Delta (\hat{Z}_0-C s_\perp)))
\nonumber\\
&=& \frac{1}{(C+2)^2}
\int d^3x (-\frac{1}{2} (C+2)^2 +C^2 -4 A-2C^2) s_\perp (\Delta (s_\perp)+O(\hat{Z}_0)
\nonumber\\
&=& -\frac{1}{2(C+2)^2}
\int d^3x ((C+2)^2 +2C^2 +8 A) s_\perp (\Delta (s_\perp)+O(\hat{Z}_0)
\nonumber\\
&=& -\frac{1}{2(C+2)^2}
\int d^3x (3C^2+4(C+1)+8 A) s_\perp (\Delta (s_\perp)+O(\hat{Z}_0)
\nonumber\\
&=& -\frac{2}{2(C+2)^2}\kappa
\int d^3x s_\perp (\Delta (s_\perp)+O(\hat{Z}_0)
\nonumber\\
&=& O(\hat{Z}_0)
\ea
where $O(\hat{Z}_0)$ collects the terms linear and quadratic in $\hat{Z}_0$. It follows that 
\be \label{6.12a}
H=H_{\perp T}+O(C,Z),\; H_{\perp T}=\int d^3x (p^{ab}_{\perp T} p_{ab}^{\perp T}- \frac{1}{4} h^{ab}_{\perp T} (\Delta h_{ab}^{\perp T})
\ee
The reduced Hamiltonian is therefore given by $\hat{H}=H_{\perp T}$.

\subsubsection{Case $C=-2$}
\label{s6.1.2}

In that case we have $u=C_0+2p_f, \; Z_L=2v+p_f-u=-C_0+2v-p_f=2v-(C_0+u)/2$ and $S=0, K=-4, N=16, C+1=-1$. Therefore 
\ba \label{6.12}
\hat{K} &=& \int d^3x(\frac{1}{2} p_\perp^2+(2v)^2-3p_s^2-\frac{24}{(16)^2}(-4(p_s-\frac{1}{2}u))^2)
\nonumber\\
&=& \int d^3x(\frac{1}{2} p_\perp^2+(2v)^2-\frac{1}{3}(p_\perp+2v)^2-\frac{3}{32}16(\frac{1}{3}(p_\perp+2v)-p_f-\frac{1}{2} C_0)^2)
\nonumber\\
&=& \int d^3x(\frac{1}{2} p_\perp^2+(2v)^2-\frac{1}{3}(p_\perp+2v)^2-\frac{3}{2}(\frac{1}{3}(p_\perp+2v)-2v+\frac{1}{2} C_0+Z_L))^2)+
\nonumber\\
&=& \int d^3x(\frac{1}{2} p_\perp^2+(2v)^2-\frac{1}{3}(p_\perp+2v)^2-\frac{1}{6}(p_\perp-4v)^2-frac{1}{3}(p_\perp-4v)(Z_L+\frac{1}{2}C_0))+O(C_0^2,Z_L^2,C_0,Z_L)
\nonumber\\
&=& \frac{1}{6}\int d^3x(3p_\perp^2+6 (2v)^2-2(p_\perp+2v)^2-(p_\perp-2(2v))^2-2(p_\perp-4v)(Z_L+\frac{1}{2}C_0))+O(C_0^2,Z_L^2,C_0 Z_L)
\nonumber\\
&=& \frac{1}{6}\int d^3x
(p_\perp^2(3-2-1)+(2v)^2(6-2-4)+p_\perp (2v)(-4+4)-2(p_\perp-4v)(Z_L+\frac{1}{2}C_0))+O(C_0^2,Z_L^2,C_0 Z_L)
\nonumber\\
&=& -\frac{1}{3}\int d^3x (p_\perp-u)(Z_L+\frac{1}{2}C_0)
+O(C_0^2,Z_L^2,C_0 Z_L)
\ea
With $Z_\perp=s_\perp,\hat{Z}_0=C s_\perp+(C+2)k=-2 Z_\perp$ and $s-f=s_\perp+k=Z_\perp+k$ in addition 
\ba \label{6.13}
&& 4(V-V_u-V_{\perp T})
=\int d^3x (-\frac{1}{2} s_\perp (\Delta s_\perp)+k(\Delta k)+\hat{Z}_0(\Delta f)-A (s-f) (\Delta (s-f))
+C (s-f)(\Delta k))
\nonumber\\
&=& \int d^3x ((1-A+C) k(\Delta k)-2 Z_\perp (\Delta f)-2A Z_\perp (\Delta k) +O(Z_\perp^2)
\nonumber\\
&=& 2 \int d^3x Z_\perp (\Delta 2 w) +O(Z_\perp^2)
\ea
where $A=-1$ when $\kappa=0, C=-2$ was used. It follows that also for $\kappa=0,C=-2$ the reduced Hamiltonian 
is given by $\hat{H}=H_{\perp T}$. The reduced Hamiltonian is therefore given by $\hat{H}=H_{\perp T}$
irrespective of the value of $C$ when $\kappa=0$.

\subsection{Case $\kappa\not=0$}
\label{s6.2}

In this case we have 
\be \label{6.14}
\hat{K} = \int d^3x (\frac{1}{2} p_\perp^2+(2v)^2-3p_s^2+\frac{1}{2}(\vec{p}+u\vec{p}_0)^T M^{-1}(\vec{p}+u\vec{p}_0))
\ee
We recall the identity (\ref{3.19}) and $d=-4\kappa/3$ and need to compute 
\ba \label{6.15}
&& (\vec{p}+u\vec{p}_0)^T 
\left( \begin{array}{cc}
1 & 1 \\
1 & 1
\end{array} \right)
(\vec{p}+u\vec{p}_0)
\nonumber\\
&=& (1,1)^T(p_f-(1+\frac{C}{4})u,p_s+\frac{C}{4}u)\;(p_f+p_s-u)=(p_f+p_s-u)^2
\nonumber\\
&& (\vec{p}+u\vec{p}_0)^T 
\left( \begin{array}{cc}
[3C+2]^2 & 3(C+2)(3C+2) \\
3(C+2)(3C+2) & [3(C+2)]^2
\end{array} \right)
(\vec{p}+u\vec{p}_0)
\nonumber\\
&=& (p_f-(1+\frac{C}{4})u,p_s+\frac{C}{4}u)^T(K,S) [K(p_f-(1+\frac{C}{4}u)+S(p_s+\frac{C}{4}u)]
=[K(p_f-(1+\frac{C}{4}u)+S(p_s+\frac{C}{4}u)]^2
\nonumber\\
&=& (K p_f+S p_s+u(\frac{C}{4}(S-K)-K))^2=(K p_f+S p_s+(C-(3C+2))u)^2=(K p_f+S p_s-2(C+1)u)^2
\nonumber\\
&=& C_0^2=(\hat{p}_\perp+2(C+1)Z_L)^2
\ea
Note that for $\kappa\not=0$ the constraint $C_0$ is absent. It follows, using $Z_L=2v+p_f-u,\;3p_s=p_\perp+2v$
\ba \label{6.16} 
\hat{K} &=& \int d^3x (\frac{1}{2} p_\perp^2+(2v)^2-3p_s^2+\frac{1}{2} \frac{4}{d}
(\kappa (p_f+p_s-u)^2-\frac{1}{12}(\hat{p}_\perp+2(C+1)Z_L)^2)
\nonumber\\
&=& \int d^3x (\frac{1}{2} p_\perp^2+(2v)^2-3p_s^2-\frac{3}{2} \frac{1}{\kappa}
(\kappa (p_f+p_s-u)^2-\frac{1}{12}(\hat{p}_\perp+2(C+1)Z_L)^2)
\nonumber\\
&=& \int d^3x (\frac{1}{2} p_\perp^2+(2v)^2-3p_s^2-\frac{3}{2} (p_f+p_s-u)^2
+\frac{1}{8\kappa}(\hat{p}_\perp+2(C+1)Z_L)^2)
\nonumber\\
&=& \int d^3x (\frac{1}{2} p_\perp^2+(2v)^2-\frac{1}{3}(p_\perp+2v)^2-\frac{3}{2} (p_f+\frac{1}{3}(p_\perp+2v)-u)^2
+\frac{1}{8\kappa}(\hat{p}_\perp+2(C+1)Z_L)^2)
\nonumber\\
&=& \int d^3x (p_\perp^2(\frac{1}{2}-\frac{1}{3}-\frac{3}{2}\frac{1}{9}))
+p_\perp(-\frac{2}{3}(2v)-\frac{3}{2}\frac{2}{3}(p_f+\frac{1}{3}(2v)-u))+(1-\frac{1}{3})(2v)^2-\frac{3}{2} (p_f+\frac{1}{3}(2v)-u)^2
\nonumber\\
&&
+\frac{1}{8\kappa}\hat{p}_\perp^2+\frac{C+1}{2\kappa} \hat{p}_\perp Z_L)+O(Z_L^2)
\nonumber\\
&=& \int d^3x (
-p_\perp(2v+p_f-u))+\frac{2}{3})(2v)^2-\frac{3}{2} (p_f+2v-u-\frac{2}{3}(2v))^2
+\frac{1}{8\kappa}\hat{p}_\perp^2+\frac{C+1}{2\kappa} \hat{p}_\perp Z_L)+O(Z_L^2)
\nonumber\\
&=& \int d^3x (\frac{2}{3}-\frac{3}{2}(\frac{2}{3})^2)(2v)^2+(-p_\perp+\frac{3}{2}\frac{2}{3}2(2v))Z_L
+\frac{1}{8\kappa}\hat{p}_\perp^2+\frac{C+1}{2\kappa} \hat{p}_\perp Z_L)+O(Z_L^2)
\nonumber\\
&=& \int d^3x \frac{1}{8\kappa}\hat{p}_\perp^2+[2 (2v)-p_\perp+\frac{C+1}{2\kappa} \hat{p}_\perp] Z_L)+O(Z_L^2)
\ea
Finally with $s-f=s_\perp+k, \; \hat{Z}_0=C s_\perp+(C+2) k$
\be \label{6.17a}
4(V-V_u-V_{\perp T})
=\int d^3x (-\frac{1}{2} s_\perp (\Delta s_\perp)+k(\Delta k)-A (s-f) (\Delta (s-f))
+C (s-f)(\Delta k)+\hat{Z}_0(\Delta f))
\ee
We distinguish again between the cases $C=-2$ and $C\not=-2$. 

\subsubsection{Case $C\not=-2$}
\label{s6.2.1}

We have $k=\frac{1}{C+2}(\hat{Z}_0-C s_\perp)$ and $s-f=\frac{1}{C+2}(\hat{Z}_0+2s_\perp)$, hence
\ba \label{6.17}
&& 4(V-V_u-V_{\perp T})
=-\frac{1}{(C+2)^2}
\int d^3x (\frac{1}{2}(C+2)^2+C^2+4A) s_\perp (\Delta s_\perp))
\nonumber\\
&&
+\int d^3x \hat{Z}_0(\Delta f+\frac{1}{(C+2)^2}[-2C-4A+C(2-C)] \Delta s_\perp))
+O(\hat{Z}_0^2)
\nonumber\\
&=& -\frac{1}{2(C+2)^2}
\int d^3x ((C+2)^2+2C^2+8A) s_\perp (\Delta s_\perp)+\int d^3x \hat{Z}_0 (\Delta (f-\frac{4A+C^2}{(C+2)^2} s_\perp))
+O(\hat{Z}_0^2)
\nonumber\\
&=& 
=-\frac{1}{2(C+2)^2}
\int d^3x ((3C^2 +4(C+1)+8A) s_\perp (\Delta s_\perp)+\int d^3x \hat{Z}_0 (\Delta (f-\frac{4A+C^2}{(C+2)^2} s_\perp))
+O(\hat{Z}_0^2)
\nonumber\\
&=& 
=-\frac{2\kappa}{(C+2)^2}
\int d^3x s_\perp (\Delta s_\perp)+\int d^3x \hat{Z}_0 (\Delta (f-\frac{4A+C^2}{(C+2)^2} s_\perp))
+O(\hat{Z}_0^2)
\ea
It follows that the reduced Hamiltonian for $\kappa\not=0, C\not=-2$ is given by
\be \label{6.18}
\hat{H}=H_{\perp T}+H_T,\; H_T=\int d^3x(\frac{1}{8\kappa}\hat{p}_\perp^2+2\kappa \hat{s}_\perp(-\Delta \hat{s}_\perp))
\ee
where $\hat{s}_\perp=\frac{1}{2(C+2)}s_\perp$ is conjugate to $\hat{p}_\perp=(C+2)p_\perp+C(p_f-2v)$.

\subsubsection{Case $C=-2$}
\label{s6.2.2}

In this case $\hat{p}_\perp=-2(p_f-2v), Z_\perp=s_\perp, Z_L=2v+p_f-u$ and the gauge invariant
canonical pair is $(\hat{f}=f-2w^a_{,a}=-k, \hat{p}_f=p_f-\frac{u}{2})=p_f-(2v+p_f-Z_L)/2=-(2v-p_f)/2+Z_L/2=\hat{p}_\perp/4+Z_L/2$
thus the gauge invariant degrees of freedom are $k$ and $\hat{p}_\perp$ which are conjugate up to a numerical factor.
As the expression (\ref{6.16}) is valid for any $C$ including $C=-2$ we can simply keep it. The only change needed is 
in $V$ as we can no longer divide by $C+2$. We have $s-f=s_\perp+k=Z_\perp+k$
\ba \label{6.19}
&& 4(V-V_u-V_{\perp T})
=\int d^3x (-\frac{1}{2} s_\perp (\Delta s_\perp)+k(\Delta k)+\hat{Z}_0(\Delta f)-A (s_\perp+k) (\Delta (s_\perp+k))
+C (s_\perp+k)(\Delta k))
\nonumber\\
&=& (1-A+C)\int d^3x k(\delta k)+O(\hat{Z}_0,Z_perp)
= -\frac{1}{2}(2A-2(C+1))\int d^3x k(\delta k)+O(\hat{Z}_0,Z_\perp)
\nonumber\\
&=& -\frac{1}{2}\kappa\int d^3x k(\delta k)+O(\hat{Z}_0,Z_\\perp)
\ea
where $C=-2$ was used. It follows that the reduced Hamiltonian in terms of $\hat{f}=-k, \hat{p}_f=\hat{p}_\perp/4$ is given by 
\be \label{6.20}
\hat{H}=H_{\perp T}+H_T,\; H_T=\int d^3x(\frac{2}{\kappa}\hat{p}_f^2+\frac{\kappa}{2} \hat{f}(-\Delta \hat{f})
\ee

\section{Self-consistent gauge fixings}
\label{s7}

We summarise the analysis up to this stage: For $\kappa=0$ the gauge invariant canonical 
pair is $(h_{ab}^{\perp T},p^{ab}_{\perp T})$ irrespective of the value of $C$ 
while for $\kappa\not=0$ there is a third gauge invariant canonical pair, whose interpretation 
depends on whether $C=-2$ or not, irrespective of the value of $A$. For $\kappa=0$ the 
reduced Hamiltonian is given by $H_{\perp T}$ which is manifestly non-negative while for 
$\kappa\not=0$ the reduced Hamiltonian is $H_{\perp T}+H_T$ where $\kappa H_T$ is non-negative.
For $\kappa\not=0$ the variables $(f,p_f),(u^a,p_a),(w_a,v^a)$ are pure gauge or constrained 
while for $\kappa=0$ in addition $s_\perp,p_\perp$ are respectively pure gauge or constrained. 

We therefore can impose additional gauge fixing conditions to complete the picture. 
As $C_a, Z_a$ is solvable for $p_a, v_a$ respectively, $Z_0$ is solvable for $f$ when $C\not=-2$ and 
$s_\perp$ when $C=-2$ respectively and $C_0$ is solvable for $p_\perp$ when $C\not=-2$ and 
for $p_f$ when $C=-2$ respectively we see that the true degrees of freedom are for $\kappa\not=0$ 
given by $s_\perp,p_\perp$ when $C\not=-2$ and $f,p_f$ when $C=-2$ respectively next to the transverse
tracefree modes. Therefore it is natural to gauge fix the conjugate variables $u_a,w_a$ and 
$p_f$ when $C\not=-2$ and $p_\perp$ when $C=-2$ for $\kappa\not=0$ and in addition 
$s_\perp$ when $C\not=-2$ and $f$ when $C=-2$ for $\kappa=0$. 
In contrast to the $\kappa=0$ case where the velocity of the variable conjugate to $C_0$ (essentially
$\dot{f})$ is free to choose, in the $\kappa\not=0$ case there is no $C_0$ and no such free velocity. 
Thus while in the $\kappa=0$ case we can impose four conditions on $h_{ab}$, solve their stability for 
$f,u^a$ and then define the free $\dot{f},\dot{u}^a$ to agree with their gauge fixed values, in the 
the $\kappa\not=0$ case things are more complicated because there are more than twice as many constraints as
there are primary ones. We discuss the procedure for a consistent gauge fixing below.

We consider first the $\kappa\not=0$ and $C\not=-2$ case and impose the gauge fixing conditions
\be \label{7.1}
u_a=w_a=p_f=0
\ee
In this gauge we have explicitly the constraint solution
\ba \label{7.2}
Z_a &=&\Delta v^a+v^b_{,ba}=0 \;\Rightarrow\; v^a=0,\; 
\hat{Z}_0=C s\perp-(C+2) f=0\; \Rightarrow\; f=\frac{C}{C+2} s_\perp,\;
\nonumber\\
C_a &=&p_a+\frac{C}{4}(s_\perp-f)_{,a}=0 \; \Rightarrow \; p_a=-\frac{C}{2(C+2)} s_{\perp,a}
\ea
and the gauge invariant observable $\hat{p}_\perp=(C+2)p_perp+C(p_f-2v)=(C+2)p_\perp$ is essentially
$p_\perp$.  

The full Hamiltonian is of the form 
\be \label{7.3} 
H=\hat{H}+\dot{u}^a C_a+H_1+H_2
\ee
where $H_1,H_2$ are linear respectively quadratic in $Z_a, Z_0$. Accordingly the only occurence of 
$p_a$ in $H$ is in $C_a$. Thus the gauge condition $u_a=0$ is automatically dynamically stable 
at $C_a=Z_a=Z_0=0$ and $u_a=w_a=f=0$ when we set the so far unspecified $\dot{u}^a=0$ in $H$. On the other hand,
$\dot{f}=\{H,f\},\; \dot{w}_a=\{H,w_a\}$ do not automatically vanish when $C_a=Z_a=Z_0=0$ and $u_a=w_a=f=0$
due to the term $H_1$ as we will now see. Thus we must find self-consistent, i.e. dynamically stable 
gauge fixings of these gauge degrees of freedom, i.e. they are in general concrete functions of the gauge 
invariant observables or true degrees of freedom. 

To that end we note that the Hamiltonian takes the form 
\be \label{7.5}
H=\hat{H}+\dot{u}^a C_a+z^a Z_a+z^0 \hat{Z}_0+O(C^2,Z^2,CZ)
\ee
where $z^\mu$ are linear functions of $(s_\perp,p_\perp),(w_a,v^a),(f,p_f),u^a$, i.e. they are independent 
of the transverse tracefree modes and $p_a$. By using the defintion of $\hat{p}_\perp$ in terms of $p_\perp, p_f, v^a$ 
we can rewrite $z^\mu$ in terms of $(\hat{s}_\perp=s_\perp/(2(C+2)),\hat{p}_\perp),(w_a,v^a),(f,p_f),u^a$. 
By using the constraints $Z_\mu$ we can eliminate
$v^a, f$ in terms of $\hat{s}_\perp,\hat{p}_\perp,w_a,u^a,p_f$. Specifically with $w=w^a_{,a}, v=v^a_{,a}$
\be \label{7.6}   
f=2(w+C\hat{s}_\perp), \; v_a=\frac{1}{2}(u^a-\Delta^{-1}p_{f,a})
\ee
Thus (\ref{7.5}) remains valid where $z^\mu$ is a linear function of $\hat{s}_\perp,\hat{p}_\perp,u_a, w_a, p_f$.
Furthermore we can write 
\ba \label{7.7}
C_a &=&p_a+\Delta w_a+w_{,a}+\frac{C}{4}(s_\perp+2w-f)_{,a}=p_a+\Delta w_a+w_{,a}+\frac{C}{4}(s_\perp-\frac{C}{C+2}s_\perp+\hat{Z}_0/(C+2))_{,a}
\nonumber\\ 
&=&
p_a+\Delta w_a+w_{,a}+C \hat{s}_{\perp,a}+\frac{C}{4(C+2)}\hat{Z}_{0,a}
=:\hat{C}_a+\frac{C}{4(C+2)}\hat{Z}_{0,a}
\ea
Thus (\ref{7.5}) can be rewritten as
\be \label{7.8}
H=\hat{H}+\dot{u}^a \hat{C}_a+z^a Z_a+\hat{z}^0 \hat{Z}_0+O(C^2,Z^2,CZ), \hat{z}_0=z_0-\frac{C}{4(C+2)}\dot{u}
\ee
The advantage of this rewriting is that
\be \label{7.9}
\{\hat{C}_a(x),u_b(y)\}=\delta_{ab}\delta(x,y)=\{Z_a(x),w_b(y)\},\;\{\hat{Z}_0(x),p_f(y)\}=(C+2)\delta(x,y)
\ee
and 
\be \label{7.10}
\{\hat{C}_a(x),w_b(y)\}=\{\hat{C}_a(x),p_f(y)\}=\{Z_a(x),u_b(y)\}=\{\hat{Z}_a(x),p_f(y)\}=\{\hat{Z}_0(x),u_b(y)\}=\{\hat{Z}_0(x),p_f(y)\}=0
\ee
This suggests to impose gauge fixing conditions of the form 
\be \label{7.11}
u^a-U^a=w_a-W_a=p_f-P=0
\ee
where $U^a, W^a,P$ are linear functions only of the conjugate pair $\hat{s}_\perp, \hat{p}_\perp$.
We define $z^\mu_\ast$ as the value of $z^\mu$ evaluated at (\ref{7.11}). Thus $z^\mu_\ast$ is itself 
a linear function of $\hat{s}_\perp, \hat{p}_\perp$. 

The stability conditions read using $\hat{H}=H_{\perp T}+H_T$
\ba \label{7.12}
&& \{H,u_a-U_a\}_{C=Z=u-U=w-W=p_f-P=0}=-\{H_T,U_a\}+\dot{u}_a=0
\nonumber\\
&& \{H,w_a-W_a\}_{C=Z=u-U=w-W=p_f-P=0}=-\{H_T,W_a\}+z^a_\ast=0
\nonumber\\
&& \{H,p_f-P\}_{C=Z=u-U=w-W=p_f-P=0}=-\{H_T,P\}+\hat{z}^0_\ast=0
\ea
We write explicitly with $\alpha=1,2,3$
\be \label{7.13}
U_\alpha=U_\alpha^1 \hat{s}_\perp+U_\alpha^2 \hat{p}_\perp,\;
W_a=W_a^1 \hat{s}_\perp+W_a^2 \hat{p}_\perp,\;
P=P^1 \hat{s}_\perp+P^2 \hat{p}_\perp
\ee
where $U_a^I, W_a^I,P^I,\; I=1,2$ are 7 x 2=14 linear operators on $L_2(\mathbb{R}^3,d^3x)$.
Now we can write (\ref{7.12}) as 
\ba \label{7.14}
&& -(\frac{1}{4\kappa} U_\alpha^1 \hat{p}_\perp+4\kappa U_\alpha^2 \Delta \hat{s}_\perp)+\dot{u}_\alpha=0
\nonumber\\
&& -(\frac{1}{4\kappa} W_a^1 \hat{p}_\perp+4\kappa W_a^2 \Delta \hat{s}_\perp)+z_a^\ast=0
\nonumber\\
&& -(\frac{1}{4\kappa} P^1 \hat{p}_\perp+4\kappa P^2 \Delta \hat{s}_\perp)+(C+2) \hat{z}_0^\ast=0
\ea
To solve this system we write explicitly
\be \label{7.15}
z_\mu=z_\mu^1 s_\perp+s_\mu^2p^\perp+z_\mu^\alpha u_\alpha+z_\mu^a w_a+z_\mu^0 p_f
\ee
where $z_\mu^I,\;I=1,2$ and $z_\mu^\alpha, z_\mu^a, z_\mu^0$ are given linear operators that 
can be extracted explicitly from the previous section. Defining $c_1=\hat{s}_\perp, c_2=\hat{p}_\perp$ 
we find with the operator matrix $\sigma=(\sigma_I^J)=\left( \begin{array}{cc} 0 & (4\kappa)^{-1}\;1 \\ 4\kappa\Delta & 0 \end{array} \right)$ 
\ba \label{7.16}
&& - U_\alpha^J \sigma_J^I c_I+\dot{u}_\alpha=0
\nonumber\\
&& (-W_a^J \sigma_J^I + z_a^I+z_a^\alpha U_\alpha^I + z_a^b W_b^I+z_a^0 P^I) c_I=0 
\nonumber\\
&& (-P^I \sigma_J^I +z_0^I+z_0^\alpha U_\alpha^I + z_0^b W_b^I+z_0^0 P^I-\frac{C}{4(C+2)}\partial^\alpha U^\alpha_J \sigma_J^I)c_I=0
\ea
where we have already used the  solution for $\dot{u}_\alpha$ in the last step. 
That solution always exists for any choice of $U_\alpha^I$ because the $\dot{u}_\alpha$ are 
free to choose.
Thus the non-trivial equations are the last two sets which are 4 x 2 = 8 equations for the 
4 x 2 operators $W_a^I, P^I$. If a solution exists, it will depend parametrically on $U_\alpha^I$. 
Denoting $W_0^I:=P^I$ we can write the $W_\mu^I$ dependent terms in (\ref{7.16}) as
\be \label{7.17}
W_b^J(-\delta^b_a \sigma_J^I+z_a^b \delta_J^I)+W_0^J (z_a^0 \delta_J^I),\,
W_b^J(z_0^b)+(-\sigma_J^I+z_0^0 \delta_J^I)
\ee
which defines an 8 x 8 matrix $\\Gamma^{bI}_{aJ}$ and which must be invertible if a solution is to exist when $z_\mu^I\not=0$
for at least one of $(\mu,I)$.
When $z^\mu_I=0$ for all $(\mu,I)$ we can always pick the trivial solution $U_\alpha^I=W_a^I=P^I=0$.
If the matrix is invertible, the solution is unique and is parametrised by the six operators $U_\alpha^I$. 
Whether or not the matrix is invertible depends entirely on the operators $z_\mu^\nu$. This condition and whether $z_\mu^I=0$ depends in
turn on the parameters $C,A$. 

In order to decide this, we need to collect the terms in $H$ linear in $C_a,Z_a, \hat{Z}_0$ which for 
$\kappa\not=0\not=C+2$ are available from section \ref{s6.2.1} (recall $g^a=2v^a+u^a,g=g^a_{,a}$)
\be \label{7.18}
H_1=\int d^3x
(\dot{u}^a C_a
-\frac{1}{2}(\tilde{g}^a Z_a +2 \tilde{g} Z_L)
+(2(2v)-p_\perp+\frac{C+1}{2\kappa} \hat{p}_\perp) Z_L
+\frac{1}{4}\hat{Z}_0 (\Delta (f-\frac{4A+C^2}{(C+2)^2} s_\perp)))
\ee
We express the coefficients of $Z_a, Z_L, \hat{Z}_0$ in terms of $c_I, u_a, w_a, p_f$ using the constraints
$Z_a,\hat{Z}_0$ i.e. 
\ba \label{7.19}
f &=& 2w+\frac{C}{C+2} s_\perp, 2v_a=u_a-\Delta^{-1}p_{f,a} \;\Rightarrow\, 2v=u-p_f, \tilde{g}_a=2u_a-\Delta^{-1}p_{f,a}, \; \tilde{g}=2u-p_f,\;
\nonumber\\
p_a &=& -(\Delta w_a+w_{,a}+\frac{C}{2(C+2)}s_\perp,\;
p_\perp=\frac{1}{C+2}(\hat{p}_\perp-C(2p_f-u))
\ea
Thus $\tilde{g}_a,\tilde{g}, 2v$ in (\ref{7.18}) can be thought of the functions of $u_a,p_f$ displayed in (\ref{7.19}). 
Then 
\ba \label{7.20}
H_1 &=& \int d^3x
(\dot{u}^a C_a
-\frac{1}{2}(\tilde{g}^a Z_a +2 \tilde{g} Z_L)
+(2(2v)-\frac{1}{C+2}(\hat{p}_\perp-C(2p_f-u))+\frac{C+1}{2\kappa} \hat{p}_\perp) Z_L
\nonumber\\
&&
+\frac{1}{4}\hat{Z}_0 (\Delta (2w+\frac{C}{C+2} s_\perp-\frac{4A+C^2}{(C+2)^2} s_\perp)))
\nonumber\\
&=& 
\int d^3x
(\dot{u}^a C_a
-\frac{1}{2}(\tilde{g}^a Z_a +2 \tilde{g} Z_L)
+(2(2v)+\frac{1}{C+2}(2p_f-u))+[\frac{C+1}{2\kappa}-\frac{1}{C+2}]\hat{p}_\perp) Z_L
\nonumber\\
&&
+\frac{1}{4}\hat{Z}_0 (\Delta (2w+(\frac{C}{C+2}-\frac{4A+C^2}{(C+2)^2}) s_\perp))
\ea
The coefficients in front of $\hat{p}_\perp, \hat{s}_\perp=s_\perp/(2(C+2))$ are respectively
\be \label{7.21}
z_2=\frac{1}{2\kappa(C+2)}((C+1)(C+2)-2\kappa)=\frac{1}{2\kappa(C+2)}(-4A-C^2/2+C),\;
4z_1=\frac{2}{C+2}(C(C+2)-4A-C^2)=\frac{2}{C+2}(2C-4A)
\ee
which determine the concrete values of $z_\mu^I$ in this case. We see that $z_\mu^I\equiv 0$ iff 
$C=0=A$ or $C=-2,A=-1$. The latter choice of parameters is not allowed as it implies 
$\kappa=C+2=0$. Therefore for the $\kappa,C+2\not=0$ class there is a distinguished 
member $C=0=A=0$ implying $\kappa=1$ for which we can choose the trivial 
$u_a=w_a=p_f=0$ as a dynamically stable
gauge fixing condition implying the constraint solutions $p_a=f=v^a=0$. 
The reduced Hamiltonian 
becomes for $C=0=A$ with $\hat{p}\perp=2 p_\perp, \hat{s}_\perp =s_\perp/4$
\be \label{7.22} 
\hat{H}=\int d^3x [
p^{ab}_{\perp T} p_{ab}^{\perp T}+\frac{1}{2} p_\perp^2+\frac{1}{4} (h^{ab}_{\perp T} (-\Delta h_{ab}^{\perp T})+\frac{1}{2} s_\perp (-\Delta s_\perp))
]
= \int d^3x [p^{ab}_\perp p_{ab}^\perp+\frac{1}{4} h^{ab}_\perp (-\Delta h_{ab}^\perp)]=:H_\perp
\ee
i.e. the natural Hamiltonian for the transverse modes. For any other 
member in this class the trivial choice is not stable. 

We will leave the general, much more involved case 
to the interested reader. However, for completeness we discuss a still relatively simple 
consistent gauge condition which covers generic values of both $A,C$. We impose the transverse gauge $h_{ab,b}=0$ i.e. $h_{ab}=h_{ab}^\perp$ 
which is a natural gauge given that the reduced Hamiltonian just depends on $h_{ab}^\perp$. 
This is equivalent to $w_a=w_a^\ast=0$. As the momentum conjugate to $w_a$ is given by $-2(\Delta v_a+v_{,a})$ which appears 
within $H$ only in $Z_a$, the dynamical stability of $w_a=0$ enforces that the coefficient $\alpha^a$ of $Z_a$ in (\ref{7.20})
must vanish. It is given by 
\be \label{7.21a}
\alpha_a=-u_a+\frac{1}{2\Delta}[-z_2 \hat{p}_\perp+\frac{1}{C+2}(2(C+1)p_f+u)]_{,a} \Rightarrow 
\alpha=\alpha^a_{,a}=-u+\frac{1}{2}[-z_2 \hat{p}_\perp+\frac{1}{C+2}(2(C+1)p_f+u)] 
\ee
Hence $\alpha_a=0$ implies 
\be \label{7.21b}
u^a_\ast=\Delta^{-1} u^\ast_{,a}, \; u_\ast=\frac{1}{2C+3}(2(C+1)p_f-z_2 (C+2)\hat{p}_\perp)
\ee
assuming $2C+3\not=0$. We also must impose a gauge fixing condition on $p_f$. Since for $w_a=0$ the 
constraint $Z_0$ implies $f_\ast=2 C\hat{s}_\perp$ and $p_f$ is conjugate to $f$ we 
pick the gauge fixing condition $p_f^\ast=z_0 \hat{p}_\perp$ for some real number $z_0$. 
It follows that 
\be \label{7.21c}
u_\ast=z_3 \hat{p}_\ast,\; z_3=\frac{1}{2C+3}(2(C+1) z_0-z_2 (C+2))
\ee
To stabilise $u_a=u_\ast$ we require
\be \label{7.21d}
\{H,u_a-u_a^\ast\}=\dot{u}^a-4\kappa z_3 \hat{s}_{\perp,a}=0
\ee
which defines $\dot{u}^a$. Finally to stabilise $p_f=p_f^\ast$ we require at $w_a=0$
\be \label{7.21e}
\{H,p_f-p_f^\ast\}=-4 z_0 \kappa \Delta \hat{s}_\perp -\frac{C}{4}\dot{u}^a_{,a}+(C+2)z_1 \Delta \hat{s}_\perp
=(-4\kappa z_0-z_3 \kappa C+(C+2) z_1)(\Delta s_\perp)=0
\ee
which can be solved for 
\be \label{7.21f}
z_0=(C+2)\frac{z_1+\frac{C \kappa}{2C+3} z_2}{2\kappa(2+C(C+1))}
\ee
i.e. $z_0$ must be chosen as a concrete function of $C,A$. As long as none of the denominators in terms of 
$A,C$ vanish, this establishes a consistent gauge fixing for generic $A,C$. In particular, it is possible 
to have $\kappa<0$ i.e. a negative definite mode in the reduced Hamiltonian. I
We see that in the $\kappa=0$
class the transverse gauge $h_{ab,b}=0$ allows $u_a\propto \Delta^{-1}\hat{p}_{\perp,a}, p_f\propto 
\hat{p}_\perp$ as consistent gauge fixing conditions while $v^a\propto \Delta^{-1}\hat{p}_{\perp,a}, p_a=-\hat{s}_{\perp,a},
f=2 C \hat{s}_\perp$. \\ 
\\
The cases $\kappa\not=0=C+2, \;\kappa=0\not=C+2,\;\kappa=0=C+2$ can be treated similarly. Of particular 
interest is the case $\kappa=0=C+2$ which is the quadratic truncation of general 
relativity. The constraints are
\be \label{7.22a}
C_a=p_a+\Delta w_a+w_{,a}-\frac{1}{2}(s_\perp+2w-f){,a}, \; C_0=2(u-2p_f),\;
Z_a=\Delta(2 v_a-u_a)+(2v-u)_{,a}+2p_{f,a}, Z_0=-2s_\perp
\ee
which are solved for $p_a, p_f, v_a, s_\perp$ respectively while 
$u_a, f, w_a, p_\perp$ can be gauged. One may check that this theory 
admits the dynamically stable  gauge choice 
\be \label{7.23}
u_a=f=w_a=p_\perp=0
\ee
implying the constraint solutions $p_a=p_f=v_a=s_\perp=0$ and the reduced Hamiltonian 
is $\hat{H}=H_{\perp T}$. This follows immediately by collecting the terms 
linear in the constraints in $H$ which is available from (\ref{6.12}), (\ref{6.13})
\be \label{7.24}
H_1=\int d^3x [\dot{f}C_0+\dot{u}^a C_a-\frac{1}{3}(p_\perp-u)(Z_L+\frac{1}{2}C_0)
+2 Z_\perp (\Delta 2 w)-\frac{1}{2}(\tilde{g}^a Z_a +2 \tilde{g} Z_L))]
\ee
where this time we express $\tilde{g}_a=2v_a+u_a$ in terms of $u_a$ using 
\be \label{7.25}
C_0=u-2p_f, Z_L=2v+p_f-u,C_a=2\Delta v_a+2p_{f,a}+(2v-u)_{,a}=2\Delta v_a+p_{f,a}=2(\Delta v_a+\frac{1}{4}u_{,a})
\ee
hence $\tilde{g}_a=u_a-\frac{1}{2}\Delta^{-1} u_{,a},\tilde{g}=\frac{1}{2}u$. It follows 
that coefficients of $Z_L, Z_a, Z_\perp$ vanish in the gauge (\ref{7.23}) and stability therefore enforces 
to choose the free coefficients $\dot{f}=\dot{u}^a=0$ as well.

\section{Conclusion and Outlook}
\label{s8}

In this work we considered the theory space defined by Poincar\'e co-variant, massless,
Lagrangians for symmetric tensor fields quadratic in its first order derivatives. 
Such Lagrangians are parametrised by four real parameters $A,B,C,D$. When $D=0$ 
the Lagrangian does not depend on all components of the tensor fields and thus 
we fixed $D=1$. For generic $A,B,C$ the action has no local symmetry invariance and 
describes ten propagating degrees of freedom in four spacetime dimensions. 
When $B=2$ and for general $A,C$ the action admits a local gauge symmetry parametrised 
by linearised diffeomorphism whose generating vector field obeys the Lorentz condition (volume 
preserving diffeomorphisms).   
Despite the fact that these gauge symmetries depend on three free functions only, the 
generic $B=2, A, C, D=1$ theory describes three rather than four propagating degrees of freedom.
For any of the $B=2,A=-\frac{1}{2}(\frac{3}{4}C^2+C+1),D=1$ theories we found only two 
propagating degrees of freedom. This latter class contains the case $C=-2$ which
is linearised general relativity whose action is invariant under all linearised diffeormorphisms and 
the case $C=-1$ whose action is invariant under volume preserving diffeomorphisms and linearised conformal 
transformations and thus only two propagating degrees of freedom are not surprising. However 
for $(A,C)\not=(-1,-2),(-3/8,-1)$ the action has no obvious local invariance in addition to the volume preserving diffeomorphisms.

In the Wigner classification of field representations of the Poincar\'e group we encounter 
massive theories of half-integral spin $j\ge 0$ and massless theories of half-integral helicity $\lambda>0$
describing $2j+1$ and $2$ propagating degrees of freedom respectively. A limiting case is the massless spin zero 
theory describing only one propagating degree of freedom. Hence the general 
$B=2,A,C,D=1$ theory describes a helicity two and a spin zero field while the general
$B=2,A=-\frac{1}{2}(\frac{3}{4}C^2+C+1),D=1$ describes only a helicity two field. 
Typically one discusses generalisations of linearised General Relativity by adding a mass term $m^2(h_{\mu\nu} h^{\mu\nu}-h^2)$ to the  
the $B=2,A=-1,C=-2,D=1$ theory which describes a massive spin two field with five propagating degrees of freedom.    
Here the augmentation of degrees of freedom is due to the mass term, the mechanism being quite similar to 
difference between the Maxwell and Proca actions for the electromagnetic field (vector potential): There are 
one primary and one secondary constraint for both actions, however, while for the Maxwell action the 
two constraints are first class, for the Proca action these form a second class pair. Since each 
first class constraint and each second class pair removes one degree of freedom, the Maxwell
action describes two propagating degrees of freedom (helicity one) while the Proca action describes 
three propagating degrees of freedom (spin one). For massless respectively massive General Relativity there 
are four primary and four secondary constraints which are all first class in the massless case while there 
are two first class constraints and three second class pairs in the massive case.

The possibility of augmentation from two to three propagating degrees of freedom by modifying General Relativity without a mass term 
while preserving Poincar\'e co-variance is perhaps surprising. Of particular interest is the form of the 
reduced Hamiltonian e.g. for $C\not=-2$
\be \label{8.1}
\hat{H}=\int d^3x (p^{ab}_{\perp T} p_{ab}^{\perp T}+\frac{1}{4} h^{ab}_{\perp T} (- \Delta h_{ab}^{\perp T}
+\frac{1}{8\kappa} \hat{p}_\perp^2+2\kappa \hat{s}_\perp (-\Delta \hat{s}_\perp))
\ee
in terms of the conjugate gauge invariant canonical pairs $(h_{ab}^{\perp T}, p^{ab}_{\perp T}),(\hat{s}_\perp, \hat{p}_\perp))$
where $\kappa=2A+\frac{3}{4}C^2+C+1\not=0$. The first term in (\ref{8.1}) is manifestly non-negative while the second term
is manifestly non-negative respectively non-positive respectively for $\sigma :={\sf sgn}(\kappa)$ positive and negative respectively.
However, for both $\sigma>0, \sigma<0$ the Hamiltonian selects a natural Fock representation based on the annihilation operators 
\be \label{8.2}
A_{ab}^{\perp T}=2^{-1/2} (2^{-1/2} [-\Delta]^{1/4} h_{ab}^{\perp T}-i 2^{1/2}[-\Delta]^{-1/4} p_{ab}^{\perp T}),\;
A^\perp=2^{-1/2} (2|\kappa|^{1/2}[-\Delta]^{1/4} \hat{s}\perp-i \frac{1}{2}|\kappa|^{-1/2}[-\Delta]^{-1/4} \hat{p}_\perp)
\ee
just that for $\sigma=-1$ the Hamiltonian is indefinite. The Poincar\'e covariant origin of $\hat{H}$ is manifest
by computing the linearised Riemann curvature $R_{\mu\nu\rho\sigma}=2\partial_{[\mu} h_{\nu][\rho,\sigma]}$ two point function
\be \label{8.3}
<\Omega, R_{\mu\nu\rho\sigma}(x)\, R_{\mu'\nu'\rho'\sigma'}(x')\;\Omega>
=8 \partial_{[\mu} \partial_{[\mu'} K_{\nu]\nu'][\rho[\rho'}\partial_{\sigma]}\partial_{\sigma']} W_2(x-x')   
\ee
Here all derivatives are with respect to $x$ and the antisymmetrisations are only between unprimed and primed indices respectively.
The distribution $W_2(x-x')$ is the two point function of the massless Klein-Gordon field in Minkowski space and 
$K$ is a Lorentz invariant tensor built from the Minkowski metric $\eta$ which depends on the values of $A,C$. 
This is clear from the fact that (\ref{8.3}) depends on all components $h_{\mu\nu}$, in particular $h_{00}=f, h_{0a}=u_a$
which is why we have to specify these via the self-consistent procedure outlined in the previous section. 
For the simplest case 
$A=C=0$ considered above implying $\kappa=1$ one finds 
\be \label{8.4}
K_{\mu\nu\rho\sigma}=\eta_{\mu(\nu}\eta_{\rho)\sigma} 
\ee
By contrast for General Relativity $C=-2, A=-1$ the form (\ref{8.3}) remains valid with 
\be \label{8.4a}
K_{\mu\nu\rho\sigma}=\eta_{\mu(\nu}\eta_{\rho)\sigma}-\frac{1}{2}\eta_{\mu\sigma}\eta_{\nu\rho}  
\ee
These claims are established in the appendix.

As mentioned in the introduction, the motivation for the present work is that the non-perturbative 
reduced phase space quantisation of General Relativity including matter     
is typically carried out by solving the Hamiltonian constraint for a matter momentum. Then, if one could solve the 
spatial diffeomorphism constraint for three of the metric momenta, the metric would retain three propagating 
degrees of freedom in this solution and a quantisation of the resulting theory is then motivated to be based on a
Poincar\'e invariant free theory with three propagating degrees of freedom. The $A=0,B=2,C=0, D=1$ theory with $\sigma=1$
appears to be the most natural candidate. 

\begin{appendix}

\section{Riemann tensor two point function}
\label{sa}

We consider the two theories described by the true degrees of freedom $(h_{ab}^{\perp T},p^{ab}_{\perp T})$
and $(h_{ab}^\perp,p^{ab}_\perp)$ respectively whose dynamics is driven by $H_{\perp T}, H_\perp$ respectively.
Moreover $h_{00}=h_{0a}=0$ in the transverse gauge for both while $h_{ab}=h_{ab}^{\perp T}, \; h_{ab}=h_{ab}^\perp$ respectively. 
The non-vanishing Poisson brackets are respectively 
\be \label{a.1}
\{p^{ab}_{\perp T}(x),h_{cd}^{\perp T}(y)\}=[\pi_{\perp T}]^{ab}\;_{cd}(x)\delta(x,y),\;
\{p^{ab}_\perp(x),h_{cd}^\perp(y)\}=[\pi_\perp]^{ab}\;_{cd}(x)\delta(x,y),\;
\ee
where 
\be \label{a.2}
[\pi_{\perp T}]^{ab}\;_{cd}=\pi^a_{(c}\pi^b_{d)}-\frac{1}{2}\pi^{ab}\pi_{cd},\;
[\pi_\perp]^{ab}\;_{cd}=\pi^a_{(c}\pi^b_{d)},\;
\pi_{ab}=\delta_{ab}-\Delta^{-1}\partial_a \partial_b
\ee
We can treat both cases simultaneously by defining for $E\ge 0$
\be \label{a.3}
[\pi_E]^{ab}\;_{cd}=\pi^a_{(c}\pi^b_{d)}-E\pi^{ab}\pi_{cd},\;
h_{ab}^E=[\pi_E]_{ab}\;^{cd} h_{cd},\; p^{ab}_E=[\pi_E]^{ab}\;_{cd} p^{cd},\;
\ee
with 
\be \label{a.4}
\{p^{ab}(x),h_{cd}(y)\}=\delta^a_{(c}\delta^b_{d)}\delta(x,y),\;
\ee
implying 
\be \label{a.5}
\{p^{ab}_E(x),h_{cd}^E(y)\}=[\pi_E]^{ab}\;_{ef} [\pi_E]^{ef}\;_{cd} \delta(x,y)
=[\pi_{2E(1-E)}]^{ab}\;_{cd}\delta(x,y)
\ee
Thus $\pi_E$ is a projector for $E=2E(1-E)$ i.e. $E=0,\frac{1}{2}$ which are precisely the values that 
we are interested in. We also define
\be \label{a.6}
H_E=\frac{1}{2}\int d^3x [2 p^{ab}_E p_{ab}^E+\frac{1}{2} h^{ab}_E (-\Delta h_{ab}^E)] 
\ee
which reproduces $H_{\perp T}, H_\perp$ for $E=\frac{1}{2},0$ respectively. 

We define the annihilation operator
\be \label{a.7}
A^E_{ab}(x)=2^{-1/2}[2^{-1/2}\sqrt{\omega}\cdot h_{ab}^E-i 2^{1/2}\sqrt{\omega}^{-1}\cdot p_{ab}^E](x), \; \omega^2=-\Delta
\ee
in terms of which 
\be \label{a.8}
H_E=\frac{1}{2}\int d^3x [A_{ab}^E]^\ast [\omega\cdot A_{ab}^E]
 \ee
The Hamiltonian equations of motion can be explicitly solved 
\be \label{a.9}
A_{ab}^E(X)=e^{ix^0 \omega}\cdot A_{ab}^E(x),\; X:=(x^0,x)
\ee
By decomposing $h_{ab}:=h_{ab}^E$ in terms of $A_{ab}^E, (A_{ab}^E)^\ast$ we also find 
the time evolution $h_{ab}(X):=h_{ab}^E(X)$ and according to section \ref{s7} we must define 
$h_{0\mu}(X)\equiv 0$. Therefore the non-vanishing Wightman 2-point functions 
of the linearised metric in the corresponding Fock representation with Fock vacuum 
$A_{ab}^E\Omega=0$ are given by 
\ba \label{a.10}
&& <\Omega,h_{ab}(X) h_{cd}(y)\Omega>=\frac{1}{\sqrt{\omega_x \omega_y}}
<\Omega, (A_{ab}^E(X)+[A_{ab}^E(X)]^\ast) \,(A_{cd}^E(Y)+[A_{cd}^E(Y)]^\ast)\Omega>=
\nonumber\\
&=&\frac{e^{i[x^0\omega_x-y^0 \omega_y]}}{\sqrt{\omega_x\omega_y}}<\Omega, A_{ab}^E(x)\; [A_{cd}^E(y)]^\ast)\Omega>
=2\pi^E_{ab,cd}(x) W_2(X-Y)
\ea
where 
\be \label{a.11}
W_2(X)=\int \frac{d^3k}{2(2\pi)^3\omega(k)}e^{-ik\cdot X},\; k^0=\omega(k)=||\vec{k}||
\ee
is the Wightman 2-point function of the massless Klein-Gordon field in Minkowski space.

The expression (\ref{a.10}) does not look Poincar\'e invariant. This is because it is with respect to 
a gauge dependent field. We therefore now compute the 2-point function of the linearised Riemann 
tensor 
\be \label{a.12}
R_{\mu\nu\rho\sigma}=-2\eta_{\sigma\lambda} \partial_{[\mu} \Gamma_{\nu]\rho}^\lambda
=-2\partial_{[\mu} \Gamma_{\sigma\nu]\rho}
=-\partial_{[\mu} (h_{\sigma\nu],\rho}+h_{\sigma\rho,\nu]}-h_{\nu]\rho,\sigma}))
=2\partial_{[\mu} h_{\nu][\rho,\sigma]}
\ee
which is gauge invariant with respect to linearised diffeomorphisms up to linear order because it
is a tensor that vanishes together with its first derivative on Minkowski space 
\be \label{a.13}
\delta_\xi R_\cdot=\xi^\mu R^{(0)}_{.\,\mu}+R^{(0)}_{\mu\cdot} \xi^\mu_{,\cdot}=O(2),\; R=R^{(0)}+R^{(1)}+..
\ee
where the order is with respect to the $h$ expansion and $\xi$ is considered as of same order as $h$.   

We must compute altogether six correlators among the electric-electric $R_{0b0d}$ (EE), electric-magnetic 
$R_{0bcd}$ (EM) and magnetic-magnetic components $R_{abcd}$ (MM) keeping in mind $h_{ab}=h_{ab}^E, h^E_{0\mu}=0$. 
These can all be written in terms of (\ref{a.10}). 
We have explicitly
\be \label{a.14}
R_{0b0d}=2\partial_{[0} h_{b][0,d]}=-\frac{1}{2}\partial_0^2 h^E_{bd},\;
R_{0bcd}=2\partial_{[0} h_{b][c,d]}=\partial_0 h^E_{b[c,d]},\; 
R_{0bcd}=2\partial_{[a} h^E_{b][c,d]}
\ee
We drop $\Omega$ from the correlators to simplify the notation.
We now claim that 
\be \label{a.15}
<R_{\mu\nu\rho\sigma}(X) R_{\alpha\beta\gamma\delta}(Y)>=
8 \partial_{[\mu} \partial_{[\alpha} K^E_{\nu][\rho \beta][\gamma}\partial_{\sigma]}\partial_{\delta]} W_2(X-Y),\; 
K^E_{\nu\rho\beta\gamma}=\eta_{\nu(\beta}\eta_{\gamma)\rho}-E\eta_{\nu\rho}\eta_{\beta\gamma}
\ee
Here antisymmetrisations are only among the indices from the beginning or the middle of the alphabet and the 
derivatives are with respect to $X$.
We proceed to the proof.\\
\\
I. MM-MM:\\
\ba \label{a.16}
&&<R_{abcd}(X) R_{efgh}(Y)>
=4\partial^X_{[a} \partial^Y_{[e} <h^E_{b][c}(X) h^E_{f][g}(Y)> \overleftarrow{\partial}^X_{d]} \overleftarrow{\partial}^Y_{h]}
=8\partial^X_{[a} \partial^Y_{[e} \pi^E_{b][c,f][g}(x) W_2(X-Y) \overleftarrow{\partial}^X_{d]} \overleftarrow{\partial}^Y_{h]}
\nonumber\\
&=& 8\partial^X_{[a} \partial^X_{[e} \pi^E_{b][c,f][g}(x) \partial^X_{d]} \partial^X_{h]} W_2(X-Y) 
=8\partial^X_{[a} \partial^X_{[e} K^E_{b][c f][g} \partial^X_{d]} \partial^X_{h]} W_2(X-Y) 
\ea
where in the third step we used that $\pi$ commutes with derivatives and that $\partial^X_\mu W_2(X-Y)=-\partial^Y_\mu W_2(X-Y)$
while in the last step we used that the antisymmetrised partial spatial derivatives delete the contribution 
$\pi_{bc}-\delta_{bc}=-\Delta^{-1}\partial_b\partial_c$ from $\pi^E_{bc,fg}=\pi_{b(f)}\pi_{g)c}-E\pi_{bc}\pi_{fg}$ and 
that $\eta_{bc}=\delta_{bc}$.\\
II. EM-MM:\\
\ba \label{a.17a}
&&<R_{0bcd}(X) R_{efgh}(Y)>
=2\partial^X_0 \partial^Y_{[e} <h^E_{b[c}(X) h^E_{f][g}(Y)> \overleftarrow{\partial}^X_{d]} \overleftarrow{\partial}^Y_{h]}
=4\partial^X_0 \partial^Y_{[e} \pi^E_{b[c,f][g}(x) W_2(X-Y) \overleftarrow{\partial}^X_{d]} \overleftarrow{\partial}^Y_{h]}
\nonumber\\
&=& 4 \partial^X_0 \partial^X_{[e} \pi^E_{b[c,f][g}(x) \partial^X_{d]} \partial^X_{h]} W_2(X-Y) 
= 4 \partial^X_0 \partial^X_{[e} K^E_{b[c f][g}(x) \partial^X_{d]} \partial^X_{h]} W_2(X-Y) 
\nonumber\\
&=& 8 \partial^X_{[0} \partial^X_{[e} K^E_{b][c f][g}(x) \partial^X_{d]} \partial^X_{h]} W_2(X-Y) 
\ea
where we used the same steps as before plus the fact that $\eta_{0a}=0$ so that $K^E_{\mu\nu,\rho\sigma}=0$
when there are an odd number of indices equal to zero.\\
III. EE-MM:\\
\ba \label{a.17}
&&<R_{0b0d}(X) R_{efgh}(Y)>
=-(\partial^X_0)^2 \partial^Y_{[e} <h^E_{bd}(X) h^E_{f][g}(Y)> \overleftarrow{\partial}^Y_{h]}
=-2(\partial^X_0)^2 \partial^Y_{[e} \pi^E_{bd,f][g}(x) W_2(X-Y) \overleftarrow{\partial}^Y_{h]}
\nonumber\\
&=& - 2(\partial^X_0)^2 \partial^X_{[e} \pi^E_{bd,f][g}(x) \partial^X_{g]} W_2(X-Y) 
= -(\partial^X_0)^2 \partial^X_{[e} (\delta_{f](b}\delta_{d)[g}-E(\delta_{bd}-\Delta_X^{-1}\partial^X_b\partial^X_d)\delta_{f][g})\partial^X_{h]} W_2(X-Y) 
\nonumber\\
&=& -2(\partial^X_0)^2 \partial^X_{[e} (\delta_{f](b}\delta_{d)[g}-E(\delta_{bd}\delta_{f][g})\partial^X_{h]} W_2(X-Y) 
     +E\partial^X_{[e}  \partial^X_b\partial^X_d\delta_{f][g})\partial^X_{h]} W_2(X-Y)
\nonumber\\
&=& -2(\partial^X_0)^2 \partial^X_{[e} K^E_{bd f][g})\partial^X_{g]} W_2(X-Y) 
     +E  \partial^X_b\partial^X_d\partial^X_{[e}\delta_{f][g})\partial^X_{h]} W_2(X-Y)
\ea
where in the last step we used the wave equation $\Box_X W_2(X-Y)=0$. On the other hand 
\ba \label{a.18}
&& 8 \partial_{[0} \partial_{[e} K^E_{b][0 f][g}\partial_{d]}\partial_{h]} W_2(X-Y)
=4(\partial_0 \partial_{[e} K^E_{b [0 f][g}\partial_{d]}\partial_{h]} W_2(X-Y)
-\partial_b \partial_{[e} K^E_{0[0 f][g}\partial_{d]}\partial_{h]} W_2(X-Y)
\nonumber\\
&=& -2(-\partial_0^2 \partial_{[e} K^E_{b d f][g}\partial_{h]} W_2(X-Y)
-\partial_b \partial_d \partial_{[e} K^E_{00 f][g} \partial_{h]} W_2(X-Y)
\ea  
which matches (\ref{a.17}) because $K_{00fg}=-E\eta_{00}\delta_{fg}=E\delta_{fg}$.\\
IV. EM-EM:\\
\ba \label{a.19}
&&<R_{0bcd}(X) R_{0fgh}(Y)>
= \partial^X_0 \partial^Y_0 <h^E_{b[c}(X) h^E_{f[g}(Y)> \overleftarrow{\partial}^X_{d]} \overleftarrow{\partial}^Y_{h]}
\nonumber\\
&=& 2 \partial^X_0 \partial^Y_0 \pi^E_{b[c,f[g}(x) W_2(X-Y) \overleftarrow{\partial}^X_{d]} \overleftarrow{\partial}^Y_{h]}
=2 (\partial^X_0)^2 
(\frac{1}{2}(\pi_{bf}\pi_{[c [g})+\pi_{b[g}\pi_{f[c}-E\pi_{b[c}\pi_{f[g]}) \partial^X_{d]} \partial^X_{h]} W_2(X-Y)
\nonumber\\
&=& 2 (\partial^X_0)^2 K^E_{b[c f[g} \partial^X_{d]} \partial^X_{h]} W_2(X-Y) 
-\partial^X_b \partial^X_f \delta_{[c [g}\partial^X_{d]} \partial^X_{h]} W_2(X-Y) 
\ea
On the other hand 
\be \label{a.20}
8 \partial^X_{[0} \partial^X_{[0} K^E_{b][c f][g} \partial^X_{d]} \partial^X_{h]} W_2(X-Y) 
=2 \partial^X_0 \partial^X_0 K^E_{b[c f[g} \partial^X_{d]} \partial^X_{h]} W_2(X-Y) 
+2\partial^X_b \partial^X_f K^E_{0[c 0[g} \partial^X_{d]} \partial^X_{h]} W_2(X-Y) 
\ee
which matches (\ref{a.19})
because $K_{0c0g}=-\frac{1}{2}\delta_{cg}$. \\
V: EE-EM:\\
\ba \label{a.21}
&&<R_{0b0d}(X) R_{0fgh}(Y)>
=-\frac{1}{2} (\partial^X_0)^2 \partial^Y_0 <h^E_{bd}(X) h^E_{f[g}(Y)> \overleftarrow{\partial}^Y_{h]}
= (\partial^X_0)^2 \partial^Y_0 \pi^E_{bdf[g}(x) W_2(X-Y)\overleftarrow{\partial}^Y_{h]}
\nonumber\\
&=&- (\partial^X_0)^3 \pi^E_{bdf[g}(x) \partial^X_{h]} W_2(X-Y)
=-(\partial^X_0)^3 (\pi_{f(b)}\pi_{d)[g}-E\pi_{bd}\pi_{f[g})(x) \partial^X_{h]} W_2(X-Y)
\nonumber\\
&=& -(\partial^X_0)^3 (\pi_{f(b)}\delta_{d)[g}-E\pi_{bd}\delta_{f[g})(x) \partial^X_{h]} W_2(X-Y)
\nonumber\\
&=& -(\partial^X_0)^3 K^E_{bdf[g} \partial^X_{h]} W_2(X-Y)
+\partial_0^X (\partial^X_f \partial^X_{(b)}\delta_{d)[g}-E\partial^X_b \partial^X_d\delta_{f[g})\partial^X_{h]} W_2(X-Y)
\ea
On the other hand 
\ba \label{a.22}
&& 8 \partial_{[0} \partial_{[0} K^E_{b][0 f] [g} \partial_{d]} \partial_{h]} W_2(X-Y)
=4 (\partial_0 \partial_{[0} K^E_{b [0 f] [g}-\partial_b \partial_{[0} K^E_{0 [0 f] [g}) \partial_{d]} \partial_{h]} W_2(X-Y)
\nonumber\\
&=& 2 (\partial_0 \partial_0 K^E_{b [0 f [g}- \partial_0 \partial_f K^E_{b [0 0 [g}
-\partial_b \partial_0 K^E_{0 [0 f [g} +\partial_b \partial_f K^E_{0 [0 0 [g}) \partial_{d]} \partial_{h]} W_2(X-Y)
\nonumber\\
&=& (-\partial_0 \partial_0 K^E_{b d f [g}\partial_0 - \partial_0 \partial_f K^E_{b 0 0 [g} \partial_d
-\partial_b \partial_0 K^E_{0 0 f [g} \partial_d -\partial_b \partial_f K^E_{0 d 0 [g}  \partial_0) \partial_{h]} W_2(X-Y)
\nonumber\\
&=& (-\partial_0^3 K^E_{b d f [g} - \partial_0 (\partial_f K^E_{b 0 0 [g} \partial_d+\partial_b K^E_{0 0 f [g} \partial_d +\partial_b \partial_f K^E_{0 d 0 [g})
\partial_{h]} W_2(X-Y)
\nonumber\\
&=& (-\partial_0^3 K^E_{b d f [g} - \partial_0 (-\frac{1}{2}\delta_{b[g}\partial_f \partial_d+E\delta_{f[g}\partial_b \partial_d-\delta_{d[g}
\partial_b \partial_f) \partial_{h]} W_2(X-Y)
\nonumber\\
&=& (-\partial_0^3 K^E_{b d f [g} +\partial_0 (\partial_f \partial_{(b}\delta_{d)[g}-E \partial_b \partial_d \delta_{f[g})
\partial_{h]} W_2(X-Y)
\ea
which matches (\ref{a.22}).\\
VI. EE-EE:\\
\ba \label{a.23}
&&<R_{0b0d}(X) R_{0f0h}(Y)>
=\frac{1}{4}(\partial^X_0)^2 (\partial^Y_0)^2 <h^E_{bd}(X) h^E_{fh}(Y)>
=\frac{1}{2}(\partial^X_0)^4 \pi^E_{b d f h}(x) W_2(X-Y)
\\
&=&\frac{1}{2}(\partial^X_0)^4 (\pi_{b(f} \pi_{h)d} -E \pi_{bd}\pi_{fh}) W_2(X-Y)
\nonumber\\
&=& \frac{1}{2}
\{(\partial^X_0)^4 K^E_{b d f h}
-(\partial_0^X)^2(\delta_{b(f} \partial_{h)} \partial_d +\partial_b \partial_{(f}\delta_{h)d})
-E[\delta_{bd}\partial_f \partial_h+\delta_{fh}\partial_b\partial_d]) +(1-E)\partial_b\partial_d \partial_f\partial_h \}
W_2(X-Y)
\nonumber
\ea
On the other hand
\ba \label{a.24}
&& 8\partial_{[0} \partial_{[0} K^E_{b][0 f] [0} \partial_{d]} \partial_{h]} W_2(X-Y)
=4
\{
\partial_0 \partial_{[0} K^E_{b [0 f] [0}-\partial_b \partial_{[0} K^E_{0[0 f] [0} 
\} 
\partial_{d]} \partial_{h]} W_2(X-Y)
\\
&=& 2
\{
 \partial_0 (\partial_0 K^E_{b [0 f [0}  -\partial_f K^E_{b [0 0 [0})
-\partial_b (\partial_0 K^E_{0[0 f [0}  - \partial_f K^E_{0[0 0 [0})
\}
\partial_{d]} \partial_{h]} W_2(X-Y)
\nonumber\\
&=& 2
\{
\partial_0^2 K^E_{b [0 f [0}  -\partial_0 (\partial_f K^E_{b [0 0 [0}+\partial_b K^E_{0[0 f [0})
+\partial_b \partial_f K^E_{0[0 0 [0})
\}
\partial_{d]} \partial_{h]} W_2(X-Y)
\nonumber\\
&=& \frac{1}{2}
\{
\partial_0^2 (K^E_{b 0 f 0} \partial_d \partial_h +K^E_{b d f h} \partial_0^2)
+\partial_0 (\partial_f K^E_{b 0 0 h} \partial_d \partial_0+\partial_f K^E_{b d 0 0} \partial_0 \partial_h
+\partial_b K^E_{0 0 f h} \partial_d \partial_0+\partial_b K^E_{0 d f 0} \partial_0 \partial_h)
\nonumber\\
&&+\partial_b \partial_f (K^E_{00 0 0} \partial_d\partial_h+ K^E_{0d 0 h} \partial_0^2)
\}
W_2(X-Y)
\nonumber\\
&=& \frac{1}{2}
\{
\partial_0^4 K^E_{b d f h}
+\partial_0^2 
(K^E_{b 0 f 0} \partial_d \partial_h +\partial_f K^E_{b 0 0 h} \partial_d +\partial_f K^E_{b d 0 0}  \partial_h
+\partial_b K^E_{0 0 f h} \partial_d +\partial_b K^E_{0 d f 0} \partial_h+K^E_{0d 0 h} \partial_b \partial_f)
\nonumber\\
&& +\partial_b \partial_f (K^E_{00 0 0} \partial_d\partial_h
\}
W_2(X-Y)
\nonumber\\
&=& \frac{1}{2}
\{
\partial_0^4 K^E_{b d f h}
+\partial_0^2 
(-\frac{1}{2}\delta_{bf}\partial_d \partial_h -\frac{1}{2}\delta_{bh}\partial_f \partial_d +E\delta_{bd} \partial_f \partial_h
+E \delta_{fh}\partial_b \partial_d -\frac{1}{2}\delta_{df}\partial_b \partial_h-\frac{1}{2} \delta_{dh} \partial_b \partial_f)
\nonumber\\
&& +(1-E)\partial_b \partial_f \partial_d\partial_h
\}
W_2(X-Y)
\nonumber\\
&=& \frac{1}{2}
\{
\partial_0^4 K^E_{b d f h}
+\partial_0^2 
(-\delta_{b(f}\partial_{h)} \partial_d+E(\delta_{bd} \partial_f \partial_h
+\delta_{fh}\partial_b \partial_d) -\delta_{d(f}\partial_{h)}\partial_b)
+(1-E)\partial_b \partial_f \partial_d\partial_h
\}
W_2(X-Y)
\nonumber
\ea
which matches (\ref{a.23}) where we used  $K^E_{0000}=1-E$.\\
\\
We do not need to verify the MM-EM, MM-EE, EM-EE correlators because $W_2(X-Y)^\ast=W(Y-X)$ hence from hermiticity of
$h_{\mu\nu}$ 
\ba \label{a.25}
&& <R_{\mu\nu\rho\sigma}(X) R_{\alpha\beta\gamma\delta}(Y)>^\ast=
<R_{\alpha\beta\gamma\delta}(Y) R_{\mu\nu\rho\sigma}(X)>=
8 \partial^X_{[\mu} \partial^X_{[\alpha} K^E_{\nu][\rho \beta][\gamma}\partial^X_{\sigma]}\partial^X_{\delta]} W_2(Y-X)
\nonumber\\
&=& 8 \partial^Y_{[\mu} \partial^Y_{[\alpha} K^E_{\nu][\rho \beta][\gamma}\partial^Y_{\sigma]}\partial^Y_{\delta]} W_2(Y-X)
=8 \partial^Y_{[\alpha} \partial^Y_{[\mu}  K^E_{\beta][\gamma \nu][\rho}\partial^Y_{\delta]} \partial^Y_{\sigma]} W_2(Y-X)
\ea
where the symmetry of the real valued tensor $K^E$ under exchange of index pairs and within each pair was exploited. 
Hence the remaining three correlators are automatically
verified as well.

\section{Axial gauge}
\label{sb}

In the previous section we verified the Lorentz covariance of the Riemann curvature 2-point function 
using the transverse gauge $h_{ab}=h_{ab}^\perp$ implying $h_{0\mu}=0$ for the 
$A=C=0$ theory for which $h^E_{ab}=h^\perp_{ab}$. In the present section
we demonstrate the expected independence of that result of the gauge condition by redoing those calculations in the axial 
gauge $h_{za}=0$ for the $A=0=C$ theory. This condition now implies rather different values for $h_{0\mu}\not=0$ which is 
why the calculations are non-trivial. First we have from $h_{ab}=h_{ab}^\perp+2 w_{(a,b)}$ the solution
\be \label{b.1}   
w_a^\ast=-\partial_z^{-1} (h_{za}^\perp-\frac{1}{2} \partial_z^{-1} h^\perp_{zz,a})
\ee
Here $I,J,K,L,..\in \{x,y\}$ are coordinate indices and 
\be \label{b.2}
(\partial_z^{-1} f)(x^1,x^2,x^3):=\int dz \frac{1}{2}{\sf sgn}(x^3-z) f(x^1,x^2,z)
\ee
is the inverse of $\partial_z$. Both $\partial_z^{\pm 1}$ are anti-selfadjoint on $L_2(\mathbb{R}^3,d^3x)$. 

For the $A=0=C$ theory the canonical Hamiltonian is explicitly given by 
\be \label{b.3}
H=\int d^3x (\dot{u}^a C_a+p_{ab} p^{ab}+\frac{1}{4} h_{ab} (-\Delta h_{ab})-(p_f-u)^2
+\frac{1}{4}(f(-\Delta f)+2(u^2+ u^a (\Delta u_a))-2s^a s_a)) 
\ee
and the constraints are 
\be \label{b.4}
C_a=p_a+s_a, \; Z_a=2p_{ab,b}+2p_{f,a}-(\Delta u_a+u_{,a}),\; Z_0=f-\Delta^{-1} s^a_{,a}
\ee
which can be solved for $p_a, v^a,f$ where $p_{ab}=p_{ab}^\perp+2 v_{a,b}$. In terms of $v^a, w_a$
\be \label{b.5}
C_a=p_a+\Delta w_a+w_{,a}, \; Z_a=2(\Delta v_a+v_{,a}) +2p_{f,a}-(\Delta u_a+u_{,a}),\; Z_0=f-2w
\ee
where $u=u^a_{,a},v=v^a_{,a}, w=w^a_{,a}$. This gives immediately 
\be \label{b.5a}
p_a^\ast=-(\Delta w_a^\ast+w^\ast_{,a}),\;f_\ast=2w^\ast,\; w^\ast=\frac{1}{2}\Delta \partial_z^{-2} h_{zz}^\perp 
\ee
while the solution for $v_a$ depends on the gauge fixing condition for $p_f$ which have to be chosen consistently with 
the cascade of stability conditions. To that end we introduce $v^a, w_a$ into (\ref{b.3})
\ba \label{b.6}
H &=&
\int d^3x (\dot{u}^a C_a+
p_{ab}^\perp p^{ab}_\perp+\frac{1}{4} h_{ab}^\perp (-\Delta h_{ab}^\perp)+2v^2-2v^a\Delta v_a+\frac{1}{2}(w (-\Delta w)-w^a(-\Delta w_a))
-(p_f-u)^2
\nonumber\\
&& +\frac{1}{4}(f(-\Delta f)+2(u^2+ u^a (\Delta u_a)-2(w^a \Delta^2 w_a-3 w^\Delta w))
\nonumber\\
&=& \int d^3x (\dot{u}^a C_a+p_{ab}^\perp p^{ab}_\perp+\frac{1}{4} h_{ab}^\perp (-\Delta h_{ab}^\perp)+2v^2-2v^a\Delta v_a+
-(p_f-u)^2
\nonumber\\
&& +\frac{1}{4}(f(-\Delta f)+2(u^2+ u^a (\Delta u_a)+4 w(\Delta w))
\nonumber\\
&=& \int d^3x (\dot{u}^a C_a+p_{ab}^\perp p^{ab}_\perp+\frac{1}{4} h_{ab}^\perp (-\Delta h_{ab}^\perp)+
(2v+p_f-u)(2v-p_f+u)-\frac{1}{2}((2 v^a+u^a)(\Delta (2 v^a-u^a)
\nonumber\\
&& +(2v+u)(2v-u)
-\frac{1}{4}(f-2w) (\Delta (f+2w))
\ea
Since $Z_a=0$ implies $Z_L:=\frac{1}{2}\Delta^{-1} Z^a_{,a}=2v+p_f-u=0$ we have with $g^a=2v^a+u^a, g=g^a_{,a}$
\ba \label{b.7}
&&\int d^3x [g^a (\Delta (2v^a-u^a))+g(2v-u)]=
\int d^3x [g^a (Z_a-2v_{,a}-2p_{f,a}+u_{,a})+g(Z_L-p_f)]
\nonumber\\
&=& \int d^3x [g^a (Z_a-Z_{L,a}-p_{f,a})+g(Z_L-p_f)]=
\int d^3x [g^a Z_a+ 2g Z_L]
\ea
Thus 
\be \label{b.8}
H = \int d^3x (p_{ab}^\perp p^{ab}_\perp+\frac{1}{4} h_{ab}^\perp (-\Delta h_{ab}^\perp)+
(2v-p_f+u)Z_L -\frac{1}{2}(g^a Z_a+2 g Z_L)
-\frac{1}{4}Z_0 (\Delta (f+2w))
\ee
We are interested in the time evolution on the constraint surface, hence we can drop terms 
quadratic in the constraints, i.e. we can use the constraints in the coefficients of $Z_a, Z_L, Z_0$.
To that end we simplify 
\be \label{b.9a}
Z_a=\Delta (2 v^a-u^a)+p_{f,a}+Z_{L,a} \; \Rightarrow \, 2 v^a=u^a-\Delta^{-1} p_{f,a},\;
g^a=2u^a -\Delta^{-1} p_{f,a},\; g=2 u-p_f 
\ee
hence 
\ba \label{b.9}
H &=& \int d^3x (\dot{u}^a C_a+p_{ab}^\perp p^{ab}_\perp+\frac{1}{4} h_{ab}^\perp (-\Delta h_{ab}^\perp)+
2(u-p_f+)Z_L -\frac{1}{2}((2 u^a-\Delta ^{-1} p_{f,a}) Z_a+2 (2u-p_f) Z_L)
- (\Delta w) Z_0)
\nonumber\\
&=& \int d^3x (\dot{u}^a C_a+p_{ab}^\perp p^{ab}_\perp+\frac{1}{4} h_{ab}^\perp (-\Delta h_{ab}^\perp)
-2p_f Z_L -u^a Z_a - (\Delta w) Z_0)
\nonumber\\
&=& \int d^3x (\dot{u}^a C_a+p_{ab}^\perp p^{ab}_\perp+\frac{1}{4} h_{ab}^\perp (-\Delta h_{ab}^\perp)
-(u^a-\Delta^{-1} p_{f,a}) Z_a - (\Delta w) Z_0)
\ea
where we integrated by parts several times. 

Since $-2(\Delta v_a+v_{,a})=-2p_{ab,b}$ is conjugate to $w_a$ the stability condition for $w_a-w_a^\ast=0$
is given by 
\be \label{b.10}
\{H,w_a-w_a^\ast\}=u_a-\Delta^{-1} p_{f,a}-\{H_\perp,w_a^\ast\}=0
\ee
which is a condition on $u_a$. To obtain it we must impose $p_f-p_f^\ast=0$ where $p_f^\ast$ depends only on the transverse modes.
In order that this is stable we require
\be \label{b.11}
\{H,p_f-p_f^\ast\}=\Delta w^\ast-\{H_\perp,p_f^\ast\}=0
\ee
By (\ref{b.5}) $w^\ast$ only depends on $h_{zz}^\perp$. Using $\{p^{ab}_\perp(x),h_{cd}^\perp(y)\}=\pi^a_{(c}\pi^b_{d)}\delta(x,y)$
(\ref{b.11}) is solved if we choose 
\be \label{b.12}
p_f^\ast=\Delta \partial_z^{-2} p_{zz}^\perp
\ee
which also yields using 
\be \label{b.13}
\{H_\perp,w_a^\ast\}=-2 \partial_z^{-1} p_{za}^\perp+\partial_z^{-2} p_{zz,a}^\perp  
\ee
that
\be \label{b.14}
u_a^\ast=\partial_z^{-2} p^\perp_{zz,a}+\{H_\perp,w_a^\ast\}=4\partial_z^{-2} \partial_{[a} p^\perp_{z]z}
\ee
in particular $u_z^\ast=0$.
Finally $u_a=u_a^\ast$ is stable by choosing
\be \label{b.14a}
\dot{u}^a:=\{H_\perp,u_a^\ast\}
\ee

By construction of $w_a^\ast$ we have $h_{za}=0$. Now combining (\ref{b.9}), (\ref{b.12}) and (\ref{b.14}) 
\be \label{b.15}
v_a^\ast=-\partial_z^{-1} (p_{za}^\perp-\frac{1}{2} \partial_z^{-1} p^\perp_{zz,a})
\ee
which is the same as (\ref{b.1}) with the substitution of $w_a,h^\perp_{za}$ by $v_a,p^\perp_{za}$ whence 
also $p_{za}=0$. This completes the construction of the gauge sector $f_\ast, p_f^\ast, u_a^\ast, p^a_\ast, w_a\ast, v^a_\ast$ 
as explicit functions of the observable sector. 

We now want to relate $h_{ab}^\perp, p^{ab}_\perp$ to $h_{IJ},p^{IJ}$. We make the Ansatz
\be \label{b.17}
h_{ab}^\perp:=\pi_a^I \pi_b^J \hat{h}_{IJ},\; p^{ab}_\perp=T^a_I T^b_J \hat{p}^{IJ},\;
\pi_a^I=\delta_a^I-\partial_a \partial^I\Delta^{-1},\;
T^a_I=\delta^a_I-\delta_a^z \partial_I \partial_z^{-1},\;
\ee
where $\{\hat{p}^{IJ}(x),\hat{h}_{KL}(y)\}:=\delta^I_{(k}\delta^J_{L)}\delta(x,y)$. One checks that 
this provides an explicit coordinatisation of the transverse sector i.e. 
\be \label{b.18} 
p^{ab}_{\perp,b}=h^{ab}_{\perp,b}=0, \; \{p^{ab}_\perp(x),h_{cd}^\perp(y)\}:=\pi^a_{(c}\pi^b_{d)}\delta(x,y)
\ee
due to the non-trivial identity 
\be \label{b.19}
T^a_I \pi^I_b=\pi^a_b
\ee
We can now compute $h_{00}^\ast=f_\ast, h_{0a}^\ast=u_a^\ast, w_a^\ast$ in terms of $\hat{h}_{IJ}$. We write 
out explicitly
\be \label{b.20}
h_{zz}^\perp=\partial_z^2 \Delta^{-2} \hat{h}^{IJ}_{,IJ},\; h_{zI}^\perp=-\partial_z \partial_K \Delta^{-1} \pi_{IJ} \hat{h}_{JK},\;
\ee
Thus from (\ref{b.1})
\ba \label{b.21}
&& h_{IJ}^\ast:=h_{IJ}^\perp+2w^\ast_{I,J}=h_{IJ}^\perp-2\partial_z^{-1}(h_{z(I}^\perp-\frac{1}{2} \partial_z^{-1} h^\perp_{zz,(I})_{,J)}
=h_{IJ}^\perp+2(\Delta^{-1}\pi_{(IK} \hat{h}_{KL,L}+\frac{1}{2} \Delta^{-2} \hat{h}_{KL,KL(I})_{,J)}
\nonumber\\
&=& \pi_{IK} \pi_{JL} \hat{h}_{KL}+2(\Delta^{-1}\hat{h}_{(IK,K}-\frac{1}{2} \Delta^{-2} \hat{h}_{KL,KL(I})_{,J)}=\hat{h}_{IJ}
\ea
Likewise 
\be \label{b.22}
p_{zz}^\perp=\partial_z^{-2} \hat{p}_{IJ,IJ},\; p_{zI}^\perp=-\partial_z^{-1} \hat{p}_{IJ,J}
\ee
Thus from (\ref{b.15})
\be \label{b.23}
p_{IJ}^\ast:=p_{IJ}^\perp+2v^\ast_{(I,J)}
=\hat{p}_{IJ}-2\partial_z^{-1}(p_{z(I}^\perp-\frac{1}{2} \partial_z^{-1} p^\perp_{zz,(I})_{,J)}
=\hat{p}_{IJ}+2\partial_z^{-2}(\hat{p}_{K(I,K}+\frac{1}{2} \partial_z^{-2} \hat{p}^\perp_{KL,KL(I})_{,J)}
=S^{-1}_{IK} S^{-1}_{JL} \hat{p}^{KL}
\ee
where we have defined 
\be \label{b.24}
S^{-1}_{IJ}:=T^a_I T^b_J\delta_{ab}=\delta_{IJ}+\partial_I \partial_J \partial_z^{-2}
\ee

That $h_{IJ}^\ast, p^{IJ}_\ast$ are no longer conjugate is not surprising because 
before reduction $v_a,w_a$ have by definition vanishing Poisson brackets with $h_{ab}^\perp, p^{ab}_\perp$
and thus $\hat{h}_{IJ}, \hat{p}^{IJ}$ while after reduction they are explicit functions of 
those. Thus we have the dual situation
\be \label{b.25}
h_{IJ}^\ast=\hat{h}_{IJ},\; h^{IJ}_\perp=S^{IK} S^{JL} \hat{h}_{KL},\;
p_{IJ}^\ast=S^{-1}_{IK} S^{-1}_{JL} \hat{p}^{KL},\; p^{IJ}_\perp=\hat{p}^{IJ}
\ee
where we have defined
\be \label{b.26}
S^{IJ}:=\pi^{IJ}=\delta^{IJ}-\partial^I \partial^J \Delta^{-1} = \delta^{ab} \pi_a^I \pi_b^J
\ee
It is not difficult to check that indeed $S^{-1}_{IK} S^{KJ}=\delta_I^J$ so the inverse notation 
has the familiar meaning.

We will also need
\be \label{b.27}
h_{00}^\ast:=f_\ast=\partial_z^{-2} \Delta h_{zz}^\perp=\Delta^{-1} \hat{h}^{IJ}_{,IJ},\;
h_{0z}^\ast:=u_z^\ast=0, \; h_{0I}^\ast:=u_I^\ast=2\partial_z^{-2}(\hat{p}^\perp_{zz,I}-\hat{p}^\perp_{zI,z})
=2 \partial_z^{-2} S^{-1}_{IJ} \hat{p}_{JK,K}
\ee
The reduced Hamiltonian can now be expressed in terms of $\hat{h}_{IJ}, \hat{p}^{IJ}$
\be \label{b.28}
\hat{H}:=H_\perp=\int d^3x (p^{ab}_\perp p_{ab}^\perp+\frac{1}{4} h^{ab}_\perp (-\Delta h_{ab}^\perp))
=\int d^3x ([S^{-1}_{IK} \hat{p}^{KL}][S^{-1}_{JL} \hat{p}^{IJ}]+ \frac{1}{4}[S^{IK} \hat{h}_{KL}][-\Delta S^{JL} \hat{h}_{IJ}])
\ee
From (\ref{b.24}), (\ref{b.26}) we see that both $S, S^{-1}$ are positive operators on $L_2(\mathbb{R}^3,d^3x)^2$ 
(we exclude zero modes) and thus they have positive square roots. Therefore (\ref{b.28}) suggests 
to define the annihilation operators ($\omega^2:=-\Delta$)
\be \label{b.29}
A_{IJ}:=2^{-1/2}((\frac{\omega}{2})^{1/2} S^{1/2}_{IK} S^{1/2}_{JL} \hat{h}^{KL}-i (\frac{\omega}{2})^{-1/2} S^{-1/2}_{IK} S^{-1/2}_{JL} \hat{p}^{KL})
\ee
in terms of which 
\be \label{b.30}
\hat{H}=\int d^3x A_{IJ}^\ast \omega A^{IJ}
\ee
The time evolution of $A_{IJ}$ is therefore simply $A_{IJ}(X)=e^{ix^0\omega_x}\cdot A_{IJ}(x),\; X=(x^0,x)$ and 
since 
\be \label{b.31}
h_{IJ}=\hat{h}_{IJ}=\omega^{-1/2} S^{-1/2}_{IK} S^{-1/2}_{JL} (A_{KL}+A_{KL}^\ast)
\ee
it follows that $(\partial_0^2-\Delta)h_{IJ}(X)=0$. Also the equations of motion following from (\ref{b.30})
imply 
\be \label{b.32}
h_{0I}=\Delta^{-1}\partial_0 h_{JK,K}
\ee

We are interested in computing the 2-point correlation functions with respect to 
the linearised curvature $R_{\mu\nu\rho\sigma}$
\ba \label{b.33}
R_{abcd} &=& 2\partial_{[a} h_{b][c,d]}
=2\partial_{[a} \delta^I_{b]} \delta^J_{[c} \partial_{d]} h_{IJ}
=2\partial_{[a} \pi^I_{b]} \delta^J_{[c} \partial_{d]} h_{IJ} 
=2\partial_{[a} h^\perp_{b][c,d]}
\nonumber\\
R_{0bcd} &=& 2\partial_{[0} h_{b][c,d]}=2\partial_{[0} \delta^J_{[c} \partial_{d]} h_{b]J}
=\partial_0 \delta_b^I \delta^J_{[c} \partial_{d]} h_{IJ}
-\partial_b \delta^J_{[c} \partial_{d]} h_{0J}
\nonumber\\
&=& \partial_0 \delta_b^I \delta^J_{[c} \partial_{d]} h_{IJ}
-\partial_b \delta^J_{[c} \partial_{d]} \Delta ^{-1} \partial_0 \partial h_{IJ,I}
\nonumber\\
&=&\partial_0 (\delta_b^I-\partial_b \partial^I \Delta^{-1}) \delta^J_{[c} \partial_{d]} h_{IJ}
=\partial_0 \pi_b^I \pi_{[c}^J \partial_{d]} h_{IJ}=\partial_0 h^\perp_{b[c,d]}
\nonumber\\
R_{0b0d}&=& 2\partial_{[0} h_{b][0,d]}
=\frac{1}{2}(\partial_0 (h_{b0,d}-h_{bd,0})-\partial_b(h_{00,d}-h_{0d,0})
\nonumber\\
&=&=\frac{1}{2}(\partial_0 (h_{b0,d}-h_{bd,0})-\partial_b(h_{00,d}-h_{0d,0}))
=\frac{1}{2}(\partial_0 \delta^I_b (h_{I0,d}-h_{Id,0})-\partial_b(\Delta^{-1} h_{IJ,IJd}-\delta^J_d h_{0J,0}))
\nonumber\\
&=& \frac{1}{2}(\partial_0 \delta^I_b (\Delta^{-1} \partial_0 h_{IJ,Jd}-\partial_0 \delta^J_d h_{IJ})-\partial_b(\Delta^{-1} h_{IJ,IJd}-\delta^J_d \Delta^{-1} \partial_0 
h_{JI,I0}))
\nonumber\\
&=&\frac{1}{2}(\partial_0^2 \delta^I_b (\Delta^{-1} h_{IJ,Jd}-\delta^J_d h_{IJ})-\partial_b(\Delta^{-2} \partial_0^2 h_{IJ,IJd}
-\delta^J_d \Delta^{-1} \partial_0^2 h_{IJ,I}))
\nonumber\\
&=&\frac{1}{2}\partial_0^2 (\delta^I_b (\Delta^{-1} h_{IJ,Jd}-\delta^J_d h_{IJ})-\partial_b(\Delta^{-2} h_{IJ,IJd}
-\delta^J_d \Delta^{-1} h_{IJ,I}))
\nonumber\\
&=&-\frac{1}{2}\partial_0^2 (\delta^I_b \delta^J_d-2\delta^I_{(b} \partial_{d)} \partial^J \Delta^{-1}+\partial_b\partial_d \partial^I\partial^J \Delta^{-2}) h_{IJ}
\nonumber\\
&=& -\frac{1}{2}\partial_0^2 \pi^I_b \pi^J_d h_{IJ}=-\frac{1}{2} \partial_0^2 h^\perp_{ab}
\ea

Thus the curvature just depends on $h^\perp_{ab}$ and its time development. Hence the 2 point function 
can be expressed in terms of 
\ba \label{b.34}
&& <h_{ab}^\perp(X) h_{cd}^\perp(Y)>=(\pi_a^I \pi_b^J)(x)(\pi_c^K \pi_d^L)(y)<h_{IJ}(X) h_{KL}(Y)>
\nonumber\\
&=& (\pi_a^I \pi_b^J)(x)(\pi_c^K \pi_d^L)(y)    (S^{-1/2}_{IM} S^{-1/2}_{JN} \omega^{-1/2})(x)
(S^{-1/2}_{KP} S^{-1/2}_{QL} \omega^{-1/2})(y) e^{i(x^0 \omega_x-y^0 \omega_y)} \delta_{M(P}\delta_{Q)N}\delta(x,y)
\nonumber\\
&=&  2 (\pi_a^I \pi_b^J)(x)(\pi_c^K \pi_d^L)(x) S^{-1}_{I(K)}(x) S^{-1}_{L)J}(x) W_2(X-Y) 
= 2 \pi_a^I \pi_b^J \pi_c^K \pi_d^L T^e_I T^f_K T^g_L T^h_J \delta_{e(f}\delta_{g)h} W_2(X-Y) 
\nonumber\\
&=& 2 \pi_a^e \pi_b^h \pi_c^f \pi_d^g \delta_{e(f}\delta_{g)h} W_2(X-Y) 
=2\pi_{a(c)}\pi_{d)b} W_2(X-Y)
\ea
By comparison of (\ref{b.34}) (\ref{a.10}) and (\ref{a.14}), (\ref{b.33}) it expectedly follows that the linearised curvature 2-point function 
in axial gauge coincides with the Lorentz covariant one in the transverse gauge derived in the previous section.

\end{appendix}

}

\end{document}